\documentclass[11pt,a4paper]{article}
\usepackage[T1]{fontenc}
\usepackage{lmodern}
\usepackage[margin=24mm,top=23mm,bottom=25mm,footskip=12mm]{geometry}
\usepackage{amsmath,amssymb,graphicx,booktabs,placeins,float,needspace}
\usepackage{microtype,caption,xcolor,cite}
\definecolor{linkblue}{HTML}{164368}
\usepackage[colorlinks=true,allcolors=linkblue,bookmarksnumbered=true]{hyperref}
\usepackage{bookmark}
\hypersetup{pdftitle={How rounding shapes the trade-off between deformation and neighbor retention in tissue spheroids},pdfauthor={Liyang Wang and Tao Zhang}}
\newcommand{\doi}[1]{\href{https://doi.org/#1}{doi:\nolinkurl{#1}}}
\newcommand{\vct}[1]{\boldsymbol{#1}}
\newcommand{\appendixsection}[2]{\FloatBarrier\Needspace{6\baselineskip}\section{#1}\label{#2}}

\begin{document}
\raggedbottom
\begin{center}
{\fontsize{16}{19}\selectfont\bfseries How rounding shapes the trade-off between deformation\\[.15em]
and neighbor retention in tissue spheroids\par}
\vspace{1.1em}
{\large Liyang Wang and Tao Zhang\textsuperscript{*}\par}
\vspace{.45em}
{\small\itshape School of Chemistry and Chemical Engineering, Shanghai Jiao Tong University,\\
Shanghai 200240, China\par}
\vspace{.3em}
{\small\textsuperscript{*}\href{mailto:zhangtao.scholar@sjtu.edu.cn}{zhangtao.scholar@sjtu.edu.cn}\par}
\end{center}
\begin{abstract}
\normalsize\noindent Surface tension can round a tissue spheroid between stimulus pulses or between release and imaging. We asked how to reach a target shape while preserving cell contacts needed for signaling.
In a three-dimensional vertex model, locally aligned cells propel themselves in groups that shear past one another, elongating the spheroid. We tracked original neighbors through two pulses with or without a pause.
Freely relaxing copies let us measure both added elongation and rounding prevented by the second pulse. At the same small gain in aspect ratio over this baseline, more original pairs were together after rest in fluid-like tissue. This advantage came from reunions and disappeared when we required continuous contact.
The rested spheroids were still rounder, however, and lost contacts as they recovered the missing elongation. At a common target shape, pausing reduced retention by about three percentage points in fluid-like tissue and one in solid-like tissue.
One explanation for slow neighbor exchange after rest is that cells first retrace their recoil. In fluid-like tissue, rotating all polarities together by $120^\circ$ nearly eliminated mean motion opposing recoil without speeding exchange. Retracing alone therefore cannot explain the delay. In uninterrupted controls the same rotation slowed both exchange and elongation.
Each fluid-like spheroid's first pause indicated how far to drive past the target to offset rounding before imaging. This cut mean absolute aspect ratio error more than tenfold compared with stopping at the target. Stronger, shorter pulses spent less time opposing rounding and preserved more contacts with less integrated drive.

\end{abstract}
\medskip
\enlargethispage{-3\baselineskip}
\section{Introduction}

As a tissue elongates, neighboring cells can stretch together or slide apart \cite{blanchard2009,wang2020anisotropy}. Which pairs stay together matters for contact-dependent signaling \cite{guignard2020} and for preserving spatial patterns as spheroids fuse \cite{daly2021}. Partial inhibition of contractility can speed up fusion even as relative motion between neighbors decreases \cite{ongenae2025}. Can we preserve more original contacts at a given shape by changing only the timing and strength of a stimulus?

In developing epithelia, stress can relax between bursts of actomyosin contraction \cite{martin2009pulses,rauzi2010,clement2017}. Lengthening the dark interval between optogenetic pulses of RhoA activation can increase junction shortening at fixed total illumination time \cite{cavanaugh2020}, an effect attributed to relaxation of residual strain \cite{staddon2019}. In a free spheroid, however, surface tension favors a sphere \cite{manning2010}. Rapid recoil can undo some of the elongation, while slower flow gives cells time to change neighbors \cite{forgacs1998,guevorkian2010,pandey2026}.

If a pause slows neighbor exchange on restart, any benefit may be lost as the next pulse restores the missing elongation. Recoil also matters after release. A spheroid leaving a microfluidic constriction, for instance, can start recovering on its way to the imaging chamber \cite{tavasso2025}. Reaching the desired shape at the first image may therefore require extra deformation before release.

What happens on restart may depend on how long cells retain a preferred direction of motion. In neutrophil-like cells, cortical asymmetry of the protein moesin biases repolarization when a chemical cue returns \cite{prenticemott2016}. Collective migration in epithelia can persist after removal of an electric field \cite{wolf2022}. We study the regime in which directional memory outlasts most of the rounding.

In our three-dimensional vertex model \cite{zhang2022,lawsonkeister2024}, we switch propulsion on and off while the polarity guiding each cell diffuses slowly. Local alignment can amplify chance variations in initially random directions. Regions moving in different directions can then shear past one another and elongate the spheroid without an imposed axis. Varying the preferred cell surface area at fixed target volume lets us compare fluid-like spheroids that readily exchange neighbors with solid-like ones that resist rearrangement.

We apply two pulses with or without a pause. At the start of the second pulse we let a copy of each spheroid relax freely. The difference in aspect ratio measures both new elongation and prevented rounding. For the same small gain over free relaxation, more original pairs are together after rest in fluid-like tissue because some have rejoined. Since the rested spheroid starts rounder, reaching a common shape takes more deformation and reverses that advantage (Sec.~\ref{sec:turnover}).

Elongation resumes before neighbor exchange recovers. A cell driven in its original direction might first retrace its recoil among familiar neighbors. If so, changing direction should bring it to new neighbors sooner. The network itself may also change. In our model, exchange can begin when an edge shared by three cells falls below a critical length. If such edges collapse or lengthen during rest, fewer remain close to the threshold and exchange may be slow in several directions.

Rotating all polarities together preserves their relative angles and leaves exchange slow after rest. Reassigning polarities locally weakens alignment and slows exchange even at matched stretch in uninterrupted controls. With the original polarities, stronger propulsion shortens the delay, as expected for a displacement threshold. A fixed waiting time for exchange, as in some planar models \cite{erdemci2021}, would be independent of strength (Sec.~\ref{sec:delay}).

We then use the rounding during the pause to estimate how far to drive past the target before release. In fluid-like spheroids, stronger, shorter pulses reach this threshold with less accumulated drive (strength times duration) and fewer lost contacts (Sec.~\ref{sec:control}).

\enlargethispage{-2\baselineskip}\section{Model and observables}\label{sec:restart}

Our spheroids contain 250 polyhedral cells (500 or 1000 in the size tests). Two cells are neighbors if they share a face. Each unit of exposed area costs energy $\Gamma$, favoring a round spheroid. Mechanical forces, fluctuations and propulsion along cell polarities move the vertices and allow neighbor exchange without division or death (Appendix~\ref{app:methods}).

The preferred cell area $A_0$ and volume $V_0$ set the target shape index $s_0=A_0/V_0^{2/3}$ \cite{bi2015,bi2016}. Our values of 5.2 and 5.8 bracket the rigidity transition near 5.4 in periodic bulk tissue \cite{merkel2018,zhang2022}. We call the spheroids solid-like and fluid-like, respectively. Under uninterrupted driving the contact network changes about four times as much in fluid-like tissue.

After 1500 model time units of preparation we drive at $v_\ast=0.00625$ for 50 units, pause for $w$ units, then drive at $rv_\ast$ for $T=50$ units (Fig.~\ref{fig:restart}a). The uninterrupted control receives the same pulses with $w=0$. We call the start of the test pulse \emph{restart} in both cases. In Sec.~\ref{sec:control} we end this pulse at a prescribed shape.

We measure shape by the ratio $A$ of the longest to shortest principal axis of the tissue volume. Denote its values at first switch-off and restart by $A_1$ and $A_w$. If $\bar S_1$ is the mean fraction of $A_1-1$ remaining after 50 units of rest, the early rounding time $\tau_{\rm relax}=-50/\ln\bar S_1$ is 89 units in solid-like and 122 in fluid-like tissue. The solid-like spheroids round faster initially, yet retain 38\% of their elongation at $w=300$, compared with 14\% in fluid-like tissue.

During rest, propulsion stops but steering and rotational diffusion continue. We set the diffusion time to 2500 units so that polarities persist through rounding. After 300 units the mean dot product with the polarity at switch-off is 0.90 in both materials, close to the 0.89 expected from diffusion alone (Table~\ref{tab:times}).

At restart we copy the geometry, polarities and random state. One copy receives the test pulse while the other continues to round freely. Subtracting their aspect ratios at time $t$ gives the \emph{excess stretch} $\epsilon_w(t)=A_w^{\rm on}(t)-A_w^{\rm free}(t)$, which includes any rounding prevented by the pulse. In Sec.~\ref{sec:perm} we redirect propulsion in the driven copy.

To measure turnover, let $H_w$ be the set of neighboring pairs at restart and $G^{\rm on}_w(t)$ and $G^{\rm free}_w(t)$ the two sets at time $t$. Excess turnover $K_w$ compares their Jaccard distances from $H_w$ in percentage points (pp),
\begin{equation}
 K_w(t)=100\,[d_J(H_w,G^{\rm on}_w(t))-d_J(H_w,G^{\rm free}_w(t))],
 \qquad d_J(A,B)=\frac{|A\triangle B|}{|A\cup B|}.
 \label{eq:contact}
\end{equation}
Here $A\triangle B$ contains pairs present in just one graph. If $K_w<0$, the driven network has changed less than the freely relaxing one. A face that disappears and reforms between observations leaves no trace in $K_w$.

Retention follows the original pairs from before the first pulse. For the initial graph $G_{\rm pre}$ and the graph $G(u_\ast)$ at observation, the percentage still or again in contact is
\begin{equation}
 R(u_\ast)=100\,\frac{|G_{\rm pre}\cap G(u_\ast)|}{|G_{\rm pre}|}.
 \label{eq:retention}
\end{equation}
The percentage $P$ counts original pairs sharing a face at every completed step through $u_\ast$, including during rest. The difference $R-P$ counts pairs whose face disappeared and reformed, with each pair counted once.

We pair branches by initial packing and dynamical seed. At a threshold we include only histories reaching it in every branch. We average paired differences within each packing and then across packings with equal weights. Resampling the nine main packings gives pointwise 95\% intervals (Appendix~\ref{app:inference}).

\Needspace{10\baselineskip}
\captionsetup{font=small,width=.98\textwidth}
\section{Original neighbors during interrupted deformation}\label{sec:turnover}

\subsection{Elongation resumes before turnover recovers}

\begin{figure}[H]
\centering
\includegraphics[width=.995\textwidth]{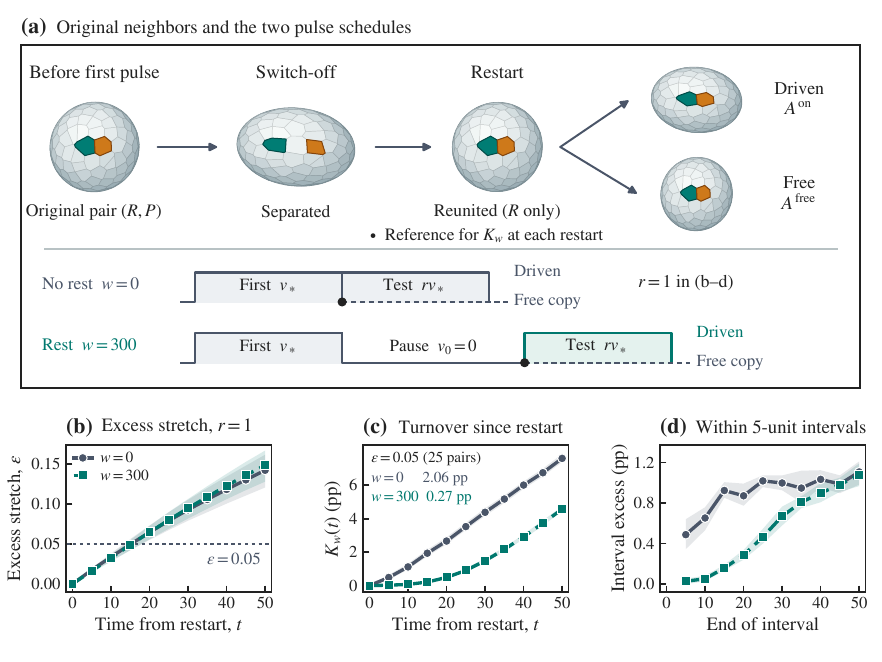}
\caption{\textbf{Elongation resumes before contact turnover recovers.}
(a)~The highlighted pair separates and reunites during the illustrated history. We track original contacts ($R,P$) from before the first pulse. Each protocol branches at its own restart (dot) into a driven and a freely relaxing copy. Both pulses last 50 units. The timelines are schematic.
(b,c)~Excess stretch and turnover relative to free relaxation. Labels in (c) compare the 25 pairs reaching $\epsilon=0.05$ in both histories.
(d)~Each copy starts each five-unit interval with a new reference graph. Curves use all 27 fluid-like pairs ($N=250$, $r=1$). Bands give pointwise 95\% intervals over nine packings.}
\label{fig:restart}
\end{figure}

The simplest reason for cells to exchange fewer neighbors after a pause would be that the spheroid elongates more slowly. Yet at unit strength, fluid-like spheroids took about 16 units to reach $\epsilon=0.05$ with or without a pause. Over this same increment, excess turnover fell from 2.06~pp without rest to 0.27~pp after rest (Fig.~\ref{fig:restart}b,c).

A contact lost early in the pulse can still contribute to turnover at the end if it remains absent. To see whether exchange itself remained slow, we measured changes over five-unit intervals, taking the neighbors at the start of each interval as the reference. The gap per interval narrowed from 0.60~pp over the first 20 units to 0.08~pp over the last 20 (Fig.~\ref{fig:restart}d).

\subsection{Original contacts at equal excess stretch and equal shape}\label{sec:original}

The slow start in Fig.~\ref{fig:restart} could preserve contacts present at restart even if many original neighbors had already separated. We therefore followed the pairs present before the first pulse. We used $r=1.5$ so that every spheroid reached both $\epsilon=0.05$ and the target $A_\ast=A_1+0.020$, just beyond its shape at first switch-off.

\begin{figure}[H]
\centering
\includegraphics[width=.995\textwidth]{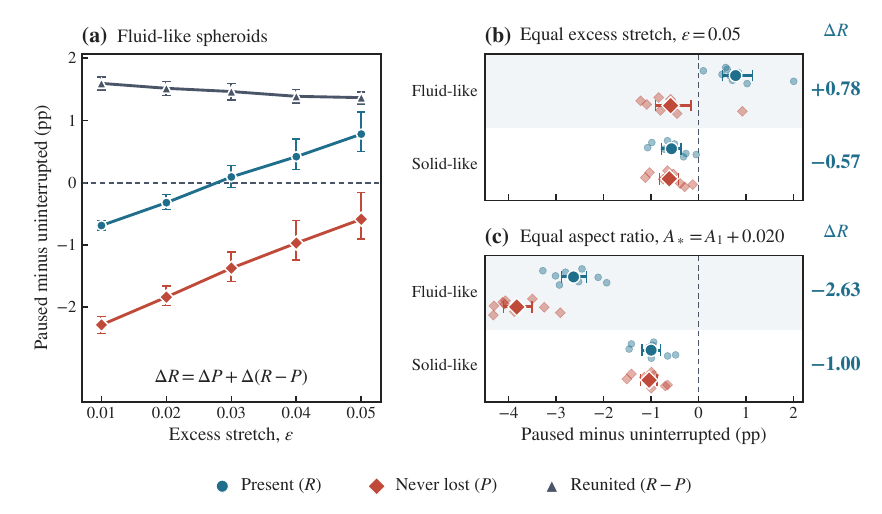}
\caption{\textbf{The effect of a pause depends on what is matched.}
Differences are paused minus uninterrupted ($r=1.5$, 27 paired histories per material).
(a)~Original contacts present at observation comprise continuous and reunited pairs. Ignoring gaps shorter than one unit largely removes the continuity deficit at $\epsilon=0.05$ (Fig.~\ref{fig:windows}b).
(b,c)~The endpoints are defined independently within each pair. In (b) the rested fluid-like spheroids remain rounder (mean $A=1.068$ versus 1.175). Small symbols show packing means, numbers give $\Delta R$ in pp and bars give pointwise 95\% intervals over nine packings.}
\label{fig:original}
\end{figure}
\FloatBarrier

The advantage of a pause in fluid-like tissue emerged as the uninterrupted controls lost neighbors. At $\epsilon=0.01$, the rested spheroids already had more reunited pairs, but the surplus fell short of the deficit in continuous contacts (Fig.~\ref{fig:original}a). By $\epsilon=0.05$ that deficit had narrowed from 2.28 to 0.59~pp. The reunion surplus, though slightly smaller than before, now more than covered it, leaving about 13 more original pairs together per rested spheroid ($+0.78$~pp).

Brief gaps may arise when the mesh rearranges reversibly near the edge length threshold of 0.02. Counting gaps shorter than one model time unit as continuous contact brought $\Delta P$ close to zero. Pairs that spent at least one unit apart still accounted for 0.76~pp of the reunion surplus (Table~\ref{tab:gap}). In solid-like tissue fewer pairs rejoined and the pause reduced retention even at matched excess stretch (Fig.~\ref{fig:original}b).

At $\epsilon=0.05$ the rested fluid-like spheroids still had a mean aspect ratio of only 1.068, compared with 1.175 in the controls. In all 27 pairs, the control had already passed $A_\ast$ while the rested spheroid had yet to reach it. Reaching $A_\ast$ took 30.3 units of propulsion after rest and 6.0 without rest. At this shape the pause cost 2.63~pp in fluid-like tissue and 1.00~pp in solid-like tissue, about 43 and 14 original pairs per spheroid (Fig.~\ref{fig:original}b,c).

The reversal also occurred when we held the control at its $\epsilon=0.05$ endpoint and varied only when we observed the rested spheroid. With the control fixed earlier at $A_\ast$, the difference at matched excess stretch was close to zero (Appendix~\ref{app:tracking}).

\subsection{Contact loss during rest and recovery}\label{sec:cost}
\FloatBarrier
At $A_1+\delta$, let $D(\delta)=R_0-R_w$ be the retention deficit after rest, in pp. At $\delta=0$ the control is already at $A_1$. Let $R_1$ and $R_{\rm start}$ denote retention before and after rest. When the driven copy first regains $A_1$, we compare its retention $R_{\rm ret}$ with $R_{\rm free}$ in the free copy. The deficit at return is
\begin{equation}
 D(0)=\underbrace{R_1-R_{\rm start}}_{\text{rest}}
     +\underbrace{R_{\rm start}-R_{\rm free}}_{\text{continued relaxation}}
     +\underbrace{R_{\rm free}-R_{\rm ret}}_{\text{effect of restarting}} .
 \label{eq:cost}
\end{equation}
Both materials lost about one percentage point during the pause and took about 25 units to regain $A_1$ (Table~\ref{tab:return}). In solid-like tissue nearly the entire deficit at return had accumulated by restart, whereas in fluid-like tissue most of it arose as the spheroids regained their earlier shape. Relative to continued relaxation, restarting propulsion cost 1.76~pp in fluid-like tissue and just 0.08~pp in solid-like tissue.

\begin{table}[!htbp]
\centering
\caption{\textbf{Where original contacts are lost on the way back to $A_1$.} Mean return time from restart and contributions to Eq.~\ref{eq:cost} in pp at $r=1.5$. The first two rows average three seeds in each of nine packings. The remaining rows use seed 123. For $n=3$ brackets give the range across packings for return time and the loss due to restarting propulsion.}
\label{tab:return}
\small
\setlength{\tabcolsep}{3.0pt}
\begin{tabular*}{\linewidth}{@{\extracolsep{\fill}}rrlrrcrrcr@{}}
\toprule
Pulse & $w$ & Tissue & $N$ & $n$ & $\bar t_{\rm ret}$ & Rest & Free & Restart & $D(0)$\\
\midrule
50 & 300 & Solid & 250 & 27 & 24.09 & 0.92 & 0.01 & 0.08 & 1.01\\
50 & 300 & Fluid & 250 & 27 & 24.89 & 1.00 & 0.05 & 1.76 & 2.81\\
\midrule
50 & 500 & Fluid & 250 & 9 & 27.98 & 1.15 & 0.04 & 1.87 & 3.06\\
\midrule
100 & 500 & Solid & 250 & 3 & 35.47 [30.31--41.16] & 0.66 & 0.00 & 0.14 [0.07--0.22] & 0.80\\
100 & 500 & Fluid & 250 & 3 & 42.58 [35.00--46.81] & 0.90 & 0.00 & 3.53 [2.09--4.93] & 4.43\\
100 & 500 & Fluid & 500 & 3 & 43.41 [40.41--47.86] & 0.45 & 0.01 & 4.54 [3.92--4.87] & 5.00\\
100 & 500 & Fluid & 1000 & 3 & 31.26 [28.82--35.29] & 0.90 & 0.00 & 2.91 [2.12--3.98] & 3.81\\
\bottomrule
\end{tabular*}
\end{table}

\Needspace{6\baselineskip}
The deficit changed little between $A_1$ and $A_\ast$. After a longer first pulse, the 500- and 1000-cell spheroids had lost about the same fraction of contacts by $t=25$ as in the short protocol. They needed longer to regain $A_1$, however, and kept losing contacts in the meantime (Appendix~\ref{app:cost}). With three packings per size and one seed this comparison is qualitative.

\FloatBarrier
\section{Direction and distance in delayed contact turnover}\label{sec:delay}
\subsection{Local displacement during the pause}

Neighboring cells can move together as the spheroid elongates. To exchange neighbors, they must also move relative to one another. We use their relative displacement during rest to estimate how far they may move before an exchange. The model imposes no waiting time.

\Needspace{6\baselineskip}
For cell $i$ we follow the $n_i$ neighbors present at first switch-off, even if some subsequently lose contact. Let $X_i$ and $Y_i$ be matrices whose rows give their volume centroids relative to that of cell $i$ at switch-off and restart, respectively. After removing the best local affine deformation \cite{falk1998}, the residual defines a length
\begin{equation}
 d_i(w)=\min_{A}\frac{\|Y_i-X_i A\|_{\rm F}}{\sqrt{n_i}} .
 \label{eq:d}
\end{equation}
Here $\|\cdot\|_{\rm F}$ is the Frobenius norm. Removing uniform shear, rotation and stretch leaves a length $d_i$ independent of the subsequent loading direction. At relative speed $\eta_m r v_\ast$ in material $m$, covering this distance takes $\tau_i=d_i/(\eta_m r v_\ast)$. We set $\eta_{\rm f}=1$ for fluid-like tissue and estimate $\eta_{\rm s}$ in Sec.~\ref{sec:growth}. The fixed-time model uses the $r=1$ delay at every strength.

To measure direction separately, we project the local motion induced by propulsion up to time $t$ onto the reverse of the displacement during a 300-unit pause. Exact reversal gives $C_w(t)=1$. At $w=0$ the reference is the recoil that would have occurred had propulsion stopped (Appendix~\ref{app:direction}). With the original polarities at unit drive, the mean projection over the full pulse was 0.63 without rest and 0.77 after rest.

\subsection{Changing the direction of propulsion at restart}\label{sec:perm}

If retracing recoil causes the delay, redirecting propulsion should accelerate exchange after rest. We rotated all polarities by $60^\circ$ or $120^\circ$ about a common random axis, preserving their relative angles. The larger rotation gives zero mean overlap with the original directions when averaged over axes. In any one spheroid, cells pointing nearly along the chosen axis turn very little (Appendix~\ref{app:perm}). To examine the role of local alignment, we separately permuted polarities within 32 regions, preserving each region's vector sum. We tested both changes with and without rest in fluid-like tissue.

\begin{figure}[!htbp]
\centering
\includegraphics[width=\linewidth]{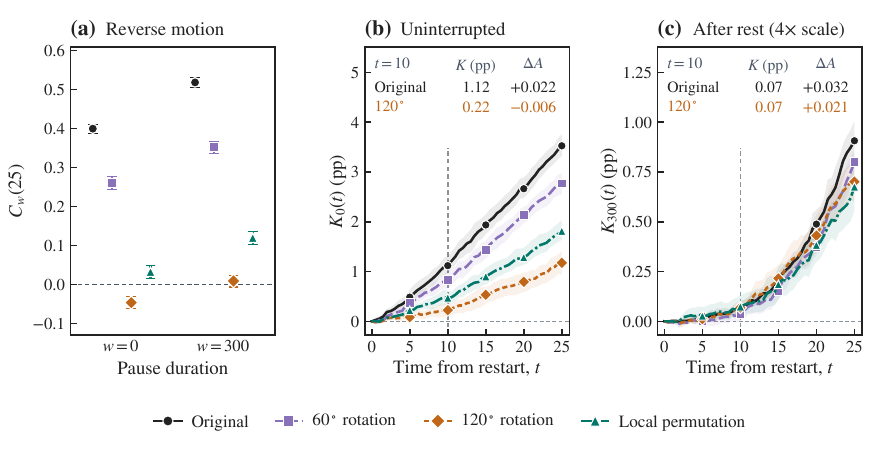}
\caption{\textbf{Suppressing reverse motion leaves exchange slow after rest.}
(a)~Net reverse projection through $t=25$. For $w=0$ the free copy supplies the 300-unit recoil reference.
(b,c)~Turnover over the same interval. Labels at $t=10$ (dashed lines) give excess turnover and the actual change $\Delta A=A(10)-A(0)$ since restart. The vertical scale in (c) is expanded fourfold. All assignments use the same 27 fluid-like histories at $r=1$. Bars and bands give pointwise 95\% intervals over nine packings.}
\label{fig:perm}
\end{figure}

\FloatBarrier
\Needspace{3\baselineskip}
After rest, a $120^\circ$ rotation almost eliminated the mean motion opposing recoil, reducing $C_{300}(25)$ from 0.52 to 0.01. Despite the change in direction, $K_{300}$ stayed near 0.07~pp at $t=10$ and was lower after rotation at $t=25$ (0.70 versus 0.91~pp). Retracing alone cannot account for the delay (Fig.~\ref{fig:perm}a,c).

Without rest, the rotation cut $K_0(10)$ from 1.12 to 0.22~pp. The rotated controls were still rounding then (Fig.~\ref{fig:perm}b), and their mean elongation over the pulse fell by more than half. At matched $\epsilon=0.05$, which they took nearly twice as long to reach, the difference in turnover was uncertain. In these uninterrupted controls, local permutation still reduced turnover at both strengths. After rest, rotation slightly increased turnover at matched stretch only at unit strength (Table~\ref{tab:turn}).

\FloatBarrier
\Needspace{9\baselineskip}
\subsection{Testing a displacement scale across drive strengths}\label{sec:alignment}

Even when cells take a new direction, they may have to move a certain distance before a contact changes. A stronger pulse should cover this distance sooner. To test this prediction with the original polarities, we divide mean turnover after rest ($w=300$) by the uninterrupted endpoint at the same strength. If exchange proceeds at a constant rate after a local delay, each neighborhood contributes in proportion to the fraction $z_i$ of the pulse left,
\begin{equation}
 Q_r(t)=\frac{\overline K_w(t;rv_\ast)}{\overline K_0(T;rv_\ast)},\qquad
 \widehat Q_r(t)=\langle z_i\rangle,\qquad
 z_i=\frac{[t-\tau_i]_+}{T}.
 \label{eq:linear}
\end{equation}
Here $[a]_+=\max(a,0)$, bars average over spheroids and brackets over cells and spheroids. The fixed-time model predicts the same normalized response at every strength. For the displacement model a change of variables instead gives
\begin{equation}
 X=rt,\qquad Y_r(X)=rQ_r(X/r),\qquad
 \widehat Y_r(X)=\frac{1}{T}\left\langle\left[X-\frac{d_i}{\eta_m v_\ast}\right]_+\right\rangle .
 \label{eq:collapse}
\end{equation}
The integrated drive $X$ corresponds to a nominal travel distance $v_\ast X$. Doubling $r$ halves the time needed to cover that distance. The factor $r$ in $Y_r$ compensates for this change in the fraction of the fixed pulse duration $T$ used to get there.

\begin{figure}[!htbp]
\centering
\includegraphics[width=.995\textwidth]{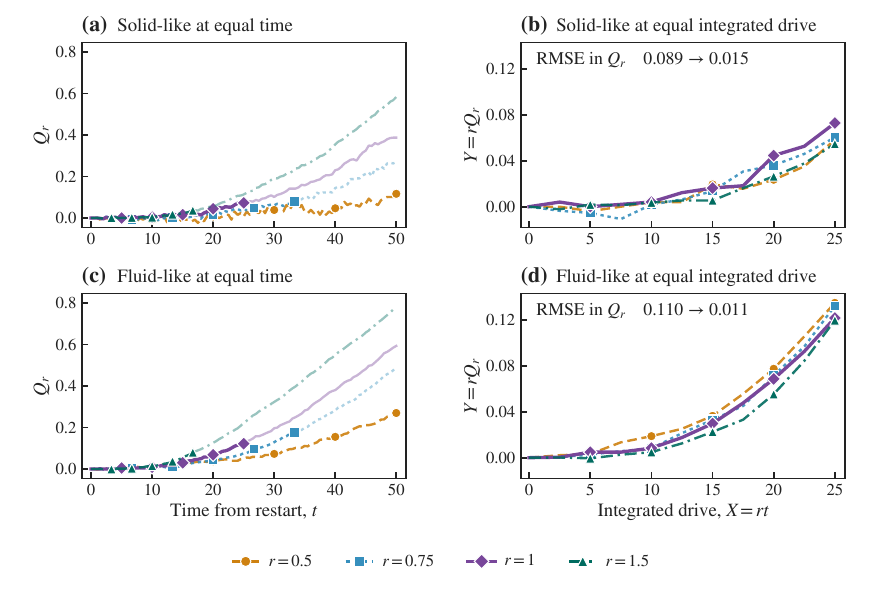}
\caption{\textbf{Early contact turnover scales with integrated drive.}
(a,c)~Normalized turnover after $w=300$ (nine packings, two additional seeds each). Faint lines extend beyond the common range $X\leq25$.
(b,d)~Multiplying by $r$ accounts for normalization at fixed pulse duration. In both columns symbols mark the same observations at $X=5,10,15,20,25$ and $t=X/r$. Arrows compare root-mean-square errors (RMSE) in $Q_r$ when matching time or drive.}
\label{fig:alignment}
\end{figure}

We used the measured unit-drive curve to test these two predictions without imposing a constant exchange rate. At $r=0.5,0.75,1.5$ we compared $Q_r(t)$ with $Q_1(t)$ at equal time and with $Q_1(rt)/r$ at equal drive.

\Needspace{5\baselineskip}
In the original solid-like series (seed 123), matching drive reduced the RMSE, but the 95\% interval for the reduction across nine packings included zero (Appendix~\ref{app:curves}). With seeds 456 and 789 on the same packings, the RMSE fell sixfold in solid-like tissue and tenfold in fluid-like tissue over the five points up to $X=25$ (Fig.~\ref{fig:alignment}).

This scaling held for the original polarity field. After a $120^\circ$ rotation, uninterrupted turnover grew more steeply with strength and the advantage of matching $X$ depended on the normalization (Appendix~\ref{app:perm}).

\FloatBarrier
\subsection{Converting propulsion into local motion}\label{sec:growth}

A group of cells moving together can travel far without changing neighbors. The same propulsion strength may therefore produce different amounts of relative motion in the two materials. We estimate this difference from uninterrupted trajectories at $r=1$. Let $B_i$ be the difference in relative centroid coordinates between driven and freely relaxing copies at $T$. Removing the best affine contribution as in Eq.~\ref{eq:d} gives
\begin{equation}
 H_m=\frac{1}{v_\ast T}\left\langle
 \min_A\frac{\|B_i-X_i A\|_{\rm F}}{\sqrt{n_i}}\right\rangle_m,
 \qquad \eta_{\rm s}=H_{\rm s}/H_{\rm f},\qquad \eta_{\rm f}=1 .
 \label{eq:conversion}
\end{equation}
At equal propulsion strength, neighboring cells in solid-like spheroids moved only 57\% as far relative to one another as in fluid-like spheroids. Accounting for this slower motion more than halved the error of the displacement model over the full pulse. With the same calibration, a fixed delay gave a slightly smaller error, although the difference was uncertain across packings.

The apparent advantage of a fixed delay arises in part from assuming that exchange proceeds at a constant rate once it begins. In solid-like controls only about 40\% of turnover occurred in the first half of the pulse. At $r=1.5$ the displacement model starts exchange earlier and consequently predicts too much turnover by midpulse. A longer fixed delay partly offsets this error. Using the measured uninterrupted response at each strength restores the advantage of the displacement model (Appendix~\ref{app:curves}).

A longer pause illustrates the distinction between onset and later exchange. Extending rest from 300 to 500 units increased $d_i$ in fluid-like tissue. At $r=1.5$ turnover differed most midway through the pulse, yet both groups finished near 73\% of the uninterrupted response (Supplementary Fig.~S1). The ratio $d_i/(\eta_m v_\ast)$ estimates the drive needed at onset. To predict the full curve we also need the subsequent rate of exchange.

\FloatBarrier
\Needspace{12\baselineskip}
\section{Setting the shape after release}\label{sec:control}
\subsection{Stopping the second pulse at a target shape}\label{sec:release}

In Fig.~\ref{fig:original}c we counted contacts as soon as each spheroid reached its target. In practice, an image taken after release may show a different shape. In one microfluidic experiment, 15--34 seconds elapsed between the last image at maximum compression and the start of imaging in the recovery chamber \cite{tavasso2025}. Allowing for recoil during this interval requires extra deformation, which may cost contacts.

We first stopped propulsion at $A_\ast=A_1+0.020$ and followed free recovery for 100 units (Appendix~\ref{app:release}). The second pulse had strength $r=1$, 1.25 or 1.5 after a 300-unit pause and $r=1$ in uninterrupted controls. We compared shapes and contacts 50 units after each release.

\Needspace{8\baselineskip}
To estimate the contact cost we count only the drive remaining after each local delay (Eq.~\ref{eq:collapse}). If the net drop $\ell_r(t)$ in $R$ since restart grows in proportion to this amount, the mean loss at unit drive for material $m$ sets the scale,
\begin{equation}
 \widehat{\ell}_r(t)=\overline{\ell_1(50)}\,\frac{B_m(rt)}{B_m(50)},\qquad
 B_m(X)=\left\langle\left[X-\frac{d_i}{\eta_m v_\ast}\right]_+\right\rangle_m .
 \label{eq:release}
\end{equation}
A stronger pulse can then preserve more contacts if it shortens the time to target enough to reduce the integrated drive, $rt_r<t_1$.

\begin{figure}[!htbp]
\centering
\includegraphics[width=\linewidth]{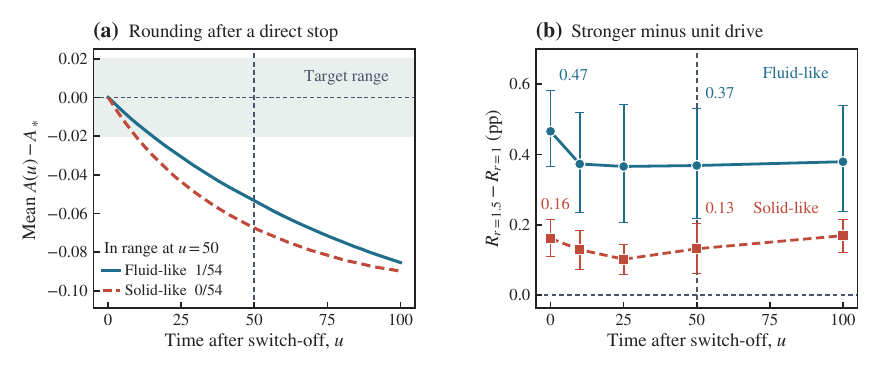}
\caption{\textbf{Rounding carries spheroids below the target after a direct stop.}
Time $u$ starts at each branch's first crossing of $A_\ast$, when propulsion stops. Vertical lines mark $u=50$.
(a)~Mean signed deviation from the target, pooling $r=1$ and 1.5 for the same 27 histories per material after $w=300$. Counts give individual outcomes within the shaded tolerance at $u=50$.
(b)~Paired retention gain at the stronger drive. Bars show 95\% intervals over nine packings.}
\label{fig:release}
\end{figure}

\FloatBarrier
At $r=1.25$ this estimate improved on assuming loss proportional to $rt$ from the outset, especially in fluid-like tissue (Fig.~\ref{fig:intermediate}).

The stronger pulse reached $A_\ast$ with less integrated drive in every pair after rest. Its advantage in fluid-like tissue was already 0.47~pp at switch-off and remained 0.37~pp at $u=50$ (Fig.~\ref{fig:release}b). By then the two strengths gave nearly the same mean aspect ratio within each material, but only one fluid-like trajectory and no solid-like trajectories remained within 0.020 of the target (Fig.~\ref{fig:release}a, Table~\ref{tab:release}).

\Needspace{11\baselineskip}
\subsection{Compensating for rounding after release}\label{sec:delivery}

We focused the compensation and tension tests on fluid-like spheroids, where both contact loss and the benefit of a stronger pulse were greater. Solid-like spheroids lost about 2\% of original contacts by $u=50$, with a gain of 0.13~pp at the higher strength. Faster initial rounding ($\bar S_1=0.571$ versus 0.663) would require a larger relative overshoot, yet 18 of 27 already needed over 50 units to reach $A_\ast$ at $r=1$ (Tables~\ref{tab:times} and~\ref{tab:release}).

If two thirds of the elongation $A-1$ survives until imaging, we need to release the spheroid with one and a half times the desired elongation. We estimate the surviving fraction $S_1$ for each spheroid from its first 50 units of rest. If it recurs after release, the target $A_{50}=A_\ast$ requires
\begin{equation}
 S_1=\frac{A_{1,50}-1}{A_1-1},\qquad
 \widehat{A}_{50}=1+S_1(A_{\rm off}-1),\qquad
 A_{\rm cmd}=1+\frac{A_\ast-1}{S_1}.
 \label{eq:delivery}
\end{equation}
Here $A_{1,50}$ and $A_{\rm off}$ are the aspect ratios 50 units into the pause and at the second switch-off. With $S_1$ ranging from 0.63 to 0.71, the mean threshold rose from 1.157 to 1.237.

\begin{figure}[!htbp]
\centering
\includegraphics[width=\linewidth]{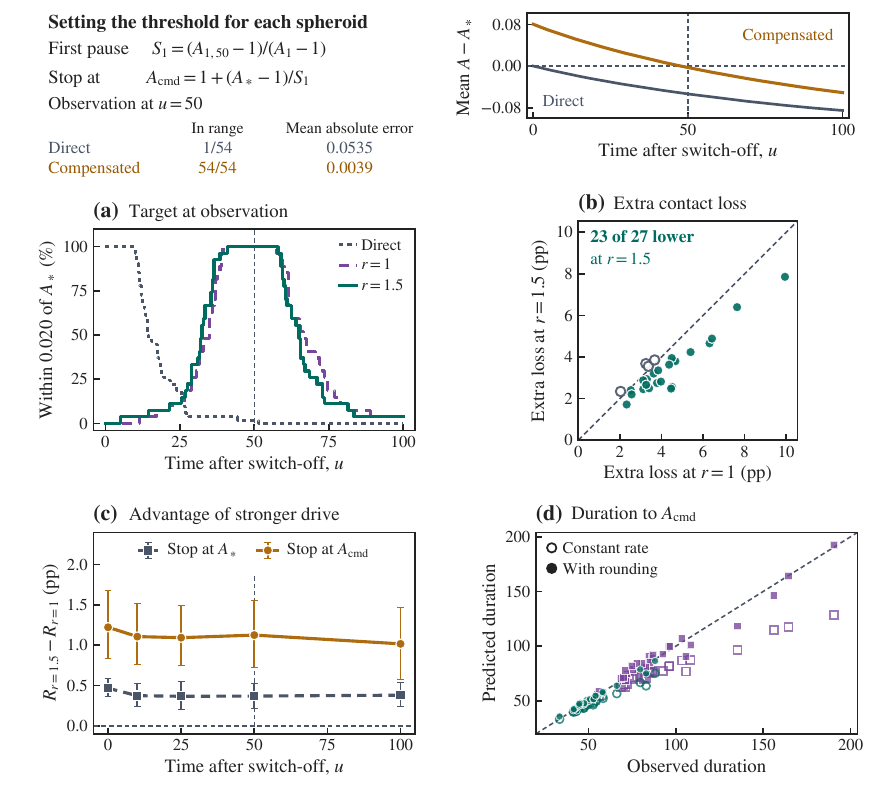}
\caption{\textbf{Compensating for rounding in fluid-like spheroids.}
Top, each spheroid sets its own threshold. Mean shape errors and counts at $u=50$ pool both strengths for the same 27 histories.
(a)~Fraction within 0.020 of $A_\ast$ after compensation, with pooled direct stops in gray.
(b)~Extra loss $R_{\rm direct}-R_{\rm compensated}$ at $u=50$ for each history. Filled points indicate a lower cost at $r=1.5$.
(c)~Stronger minus unit-drive retention (95\% packing intervals).
(d)~Duration at $r=1$ (squares) and 1.5 (circles). Open symbols extrapolate the rate up to $A_\ast$. Filled symbols include rounding. Diagonals indicate equality.}
\label{fig:delivery}
\end{figure}
\FloatBarrier

The spheroids now approached the target as they rounded up (Fig.~\ref{fig:delivery}a). At $u=50$ ($0.41\,\tau_{\rm relax}$), mean absolute error in aspect ratio fell from 0.0535 to 0.0039. Only one direct stop came within 0.020 of the target, whereas all 54 compensated trajectories came within 0.010 (Appendix~\ref{app:accuracy}).

Every spheroid lost contacts through the extra elongation. The stronger pulse reduced this cost in 23 of 27 histories, from 4.22 to 3.47~pp on average (Fig.~\ref{fig:delivery}b). This difference widened its retention advantage from 0.37 to 1.13~pp at $u=50$, about 18 additional original pairs per spheroid (Fig.~\ref{fig:delivery}c). The mean gain was the same at the return through $A_\ast$ (Appendix~\ref{app:delivery}).

\subsection{Rounding during propulsion and the cost of elongation}\label{sec:kinematic}

Both pulses took each spheroid to the same shape. To understand why the stronger pulse cost fewer contacts, we examined how long each spent opposing recoil.

The last part of the extension was disproportionately slow. Extrapolating the mean rate up to $A_\ast$ underestimated the time to $A_{\rm cmd}$ by 16 units at unit strength and four at $r=1.5$ (Fig.~\ref{fig:delivery}d).

\Needspace{7\baselineskip}
Surface tension opposes elongation throughout the pulse. For $a=A-1$, let $a_w=A_w-1$ at restart and $a_c=A_{\rm cmd}-1$ at the stopping threshold. Combining constant propulsion $rg$ with rounding at the rate inferred from the first pause gives
\begin{equation}
 \dot a=rg-ka,\qquad k=-\frac{\ln S_1}{50},\qquad
 r\widehat{t}_r=\int_{a_w}^{a_c}\frac{\mathrm{d}a}{g-ka/r}
 =\frac{r}{k}\ln\!\left(\frac{rg-ka_w}{rg-ka_c}\right).
 \label{eq:kinematic}
\end{equation}
During prolonged free relaxation, rounding slows as the spheroid approaches a sphere (Table~\ref{tab:times}). The driven spheroid moves toward larger elongations, where we approximate the opposing rate by $ka$. We infer $g$ from the time to reach $A_\ast$ at unit drive, then use the same $g$ to predict the time to $A_{\rm cmd}$ at both strengths.

In the absence of rounding ($k=0$), a stronger pulse would simply cover the same distance in less time, leaving the integrated drive unchanged. With rounding, part of the propulsion goes into maintaining the elongation already gained. This fraction, $ka/(rg)$, grows as the spheroid elongates and falls as $r$ increases. Thus, for $rg>ka_c$, the stronger pulse requires less integrated drive to reach $a_c$.

For the higher threshold, the predicted mean durations agreed with measurements to within 1\% at both strengths (Table~\ref{tab:delivery}). The stronger pulse used less integrated drive in every pair, lowering the mean from 94.3 to 78.6. Even with these measured durations, the predicted contact gain was about half a percentage point too large (Appendix~\ref{app:delivery}).

\subsection{Changing the surface tension at restart}\label{sec:chi}

If the stronger pulse saves drive because it spends less time opposing rounding, it should save more when rounding is faster. At switch-off, $\chi=ka_c/g$ compares rounding with unit propulsion. As $\chi$ approaches one, elongation nearly stalls at unit strength. Writing $\lambda=a_w/a_c$ and $X_r=rt_r$ gives
\begin{equation}
 \frac{g\widehat X_r}{a_c}=J_r(\chi,\lambda)
 =\int_\lambda^1\frac{\mathrm{d}z}{1-\chi z/r}
 =\frac{r}{\chi}\ln\frac{1-\lambda\chi/r}{1-\chi/r},
 \qquad
 \widehat F=1-\frac{J_{1.5}}{J_1}.
 \label{eq:chi}
\end{equation}
Raising $r$ from 1 to 1.5 saves a fraction $\widehat F\simeq(1+\lambda)\chi/6$ of the drive for weak rounding. For a nearly spherical start ($\lambda\simeq0$) the prediction depends mainly on $\chi$.

When $B_{\rm f}(X)$ in Eq.~\ref{eq:release} grows with unit slope, the retention gain at switch-off is approximately $b_R(X_1-X_{1.5})$, with $b_R=\overline{\ell_1(50)}/B_{\rm f}(50)$. This gain should persist if both branches lose the same fraction of original contacts during subsequent rounding. The corresponding prediction for the scaled gain $g(R_{1.5}-R_1)/(b_R a_c)$ is $J_1-J_{1.5}$, a second function of $\chi$ alone in the limit $\lambda=0$.

To vary the restoring force at fixed geometry we changed $\Gamma$ from 0.50 to 0.25 or 0.60 at restart in one realization of each packing. We kept the switch-off shape fixed and scaled $k$ with $\Gamma$ (Appendix~\ref{app:gamma} compares measured rates).

\begin{figure}[!htbp]
\centering
\includegraphics[width=\linewidth]{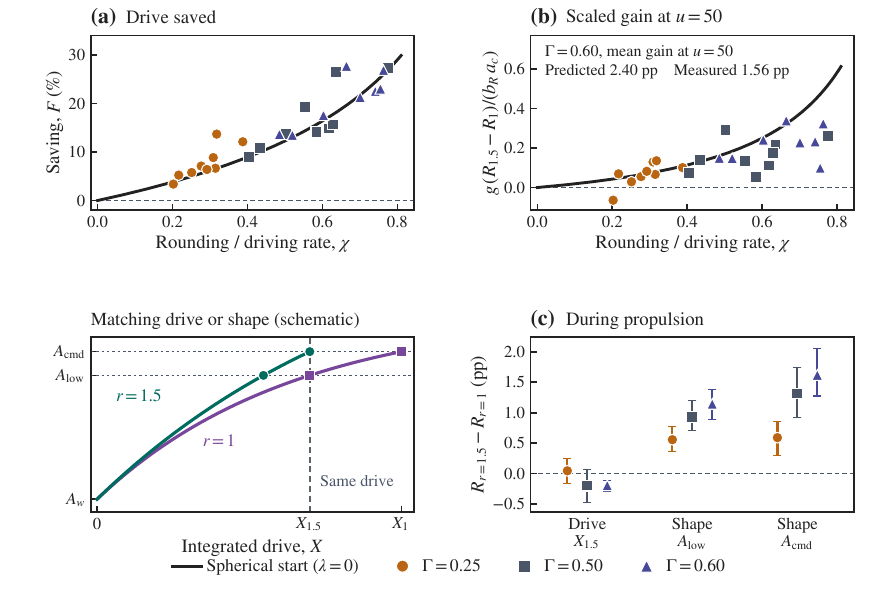}
\caption{\textbf{Drive saved and contacts retained as surface tension varies.}
(a,b)~Drive saved and scaled gain at $u=50$ versus relative rounding strength. Curves assume $\lambda=0$. The means in (b) use unscaled gains and individual starting shapes (Table~\ref{tab:gamma}).
Lower left, Eq.~\ref{eq:kinematic} illustrates equal drive (vertical) and equal shapes (horizontal).
(c)~Retention during propulsion, stronger minus unit drive. Bars give paired 95\% intervals. Data use 9, 9 and 8 completed pairs in order of increasing $\Gamma$ (seed 123).}
\label{fig:gamma}
\end{figure}

\Needspace{4\baselineskip}
Among pairs that reached the stopping shape, the mean saving rose from 8\% at low tension to 21\% at high tension (Fig.~\ref{fig:gamma}a). At high tension the unit pulse in the slowest of nine packings fell short of the threshold, so the latter mean covers only the other eight. The stronger recoil also left the spheroids rounder after release.

At the altered tensions the stronger pulse preserved more contacts at $u=50$ in 16 of 17 completed pairs (Fig.~\ref{fig:gamma}b, Table~\ref{tab:gamma}). The comparison during propulsion depends on what we hold fixed. By $X_{1.5}$ the stronger pulse has reached $A_{\rm cmd}$ while the unit pulse has reached only $A_{\rm low}$. At high tension the unit pulse still retains more contacts at that drive. At the same shape $A_{\rm low}$, however, the stronger pulse retains more contacts in every completed pair across all tensions (Fig.~\ref{fig:gamma}c).
\FloatBarrier

\FloatBarrier
\subsection{Contact loss during the extra interval of unit drive}\label{sec:contactloss}

At the drive where the stronger pulse stops, the unit pulse still has to cover the interval from $A_{\rm low}$ to $A_{\rm cmd}$. At high tension we can predict the drive required for this last stretch quite accurately. The predicted saving is 20.7\%, compared with 20.8\% measured. Applying the loss rate from short pulses, however, predicts a retention gain of 2.40~pp at $u=50$, well above the observed 1.56~pp (Fig.~\ref{fig:gamma}a,b, Table~\ref{tab:gamma}).

\Needspace{8\baselineskip}
Let $\mathcal R_r(X)$ denote retention during propulsion and $\Delta R_{\rm rel}$ the difference in retention changes over 50 units of free rounding (stronger minus unit drive). The gain at observation is
\begin{equation}
 \Delta R_{50} =
 \underbrace{\mathcal R_{1.5}(X_{1.5})-\mathcal R_1(X_{1.5})}_{\text{at equal drive}}
 +\underbrace{\mathcal R_1(X_{1.5})-\mathcal R_1(X_1)}_{\text{extra driving at unit strength}}
 +\Delta R_{\rm rel}.
 \label{eq:gain}
\end{equation}
Most of the overestimate arose as the unit pulse advanced from $A_{\rm low}$ to the threshold. Over this interval it lost 1.81~pp of original contacts, 0.61~pp less than the short-pulse rate predicted. Smaller contributions came from the initial difference at equal drive ($-0.19$~pp) and subsequent rounding ($-0.06$~pp, Appendix~\ref{app:gamma}).

The population of small interfaces changes as the spheroid elongates. At high tension, over 70\% of the small original contacts at switch-off had larger faces at restart (Supplementary Fig.~S2d). Moreover, a pair that separates can rejoin before observation (Supplementary Fig.~S3). Shape dynamics predict how much drive the stronger pulse saves. Predicting the corresponding gain in contacts requires a description of how interfaces shrink, disappear and reform.

\FloatBarrier
\Needspace{10\baselineskip}
\section{Discussion and experimental outlook}\label{sec:discussion}

A spheroid can recover its shape without recovering its neighbors. During a pause, both materials lose about one percentage point of their original contacts. The difference emerges on the way back. In solid-like tissue, cells largely keep the neighbors they had at restart. In fluid-like tissue, the return costs more contacts than the pause itself, even though exchange is slow at first (Table~\ref{tab:return}).

An early image of the fluid-like spheroids could suggest the opposite. At $\epsilon=0.05$ more original pairs are together after a pause because some have rejoined. Since short gaps may reflect reversible changes of the mesh near the exchange threshold, we also counted pairs that spent at least one model unit apart and then shared a face throughout the final ten units. Their share rose from 0.16\% without rest to 1.02\% with rest, a difference of 0.86~pp (Table~\ref{tab:gap}). Such changes resemble reversible rearrangements under cyclic shear \cite{keim2014,keim2019}.

The delay on restart survived a change in propulsion direction. Halfway through the pulse both turnover and mean motion opposing recoil were lower after rotation (Fig.~\ref{fig:perm}). The much larger effect in uninterrupted controls suggests that continued loading in the original directions favors exchange in an already deformed network \cite{patinet2020}. Rotation also slowed elongation in those controls, however, and at matched stretch we could no longer resolve a difference in turnover (Table~\ref{tab:turn}).

One change during rest could delay exchange in several directions. The fraction of edges just above the exchange threshold fell by more than two thirds (Appendix~\ref{app:direction}). With fewer edges close to collapse, a neighborhood may need to deform appreciably before the next exchange. This would give the displacement scale in Fig.~\ref{fig:alignment} a geometric origin. Following the same edges under different loading directions from a common relaxed configuration would test this explanation.

For shape control, the pause provides a measurement we would otherwise lack. The outline alone tells us how much elongation survives over the intended delay before imaging. Using that fraction again after the second pulse placed the fluid-like spheroids near the target for a window around the intended observation time (Appendix~\ref{app:accuracy}). Repeated loading may change the fraction. In cyclic compression experiments, more of the midplane area change persisted after unloading with each of three cycles \cite{pandey2026} (Appendix~\ref{app:optical}). Tracking the outline after each release would indicate when to update the stopping threshold.

The saving in integrated drive depends on the competition between elongation and rounding while the pulse is on. Even for nonlinear recovery, if $\dot a=r g(a)-q(a)>0$, an increment $\mathrm{d}a$ requires $\mathrm{d}X=\mathrm{d}a/[g(a)-q(a)/r]$. Wherever rounding opposes elongation ($q>0$), increasing $r$ reduces the drive needed to traverse the same range of shapes.

\paragraph{Scope and limitations.}
This rate argument extends to external loading or contractile pulses if the driving rate scales with stimulus strength and the restoring rate at a given shape stays fixed. Since optogenetic control of contractility or adhesion can affect both \cite{cavanaugh2020,wagner2025,wegner2026}, an experiment could test these conditions by measuring elongation and free recovery at each intensity.

We calibrated each spheroid individually (Fig.~\ref{fig:delivery}). The measurement took the first 50 units of a 300-unit pause common to both stopping rules. Adding that pause solely for calibration would have a cost, since fluid-like spheroids lost 1.00~pp of original contacts over the full pause (Table~\ref{tab:return}). For single-pass devices a population mean $\bar S_1$ could replace the individual measurement. Its accuracy would depend on variation across spheroids and between pulses.

\Needspace{6\baselineskip}
Predicting which neighbors remain in contact also requires knowing how the stimulus loads individual interfaces and which are close to disappearing (Appendix~\ref{app:cost}). We chose slow rotational diffusion and fixed steering coefficients so that the preferred migration directions would persist through most of the rounding (Appendix~\ref{app:times}). Faster diffusion would shorten individual directional memory, whereas stronger alignment could sustain a common direction even as individual polarities change.

A polarity marker combined with three-dimensional membrane imaging would allow independent measurements of directional persistence, junction remodeling and rounding. For small interfaces, the inferred duration of contact depends on the area threshold used to identify neighbors in segmented images. Supplementary Sec.~S2 illustrates this measurement issue using unpulsed organoid movies. With freely relaxing controls for each pulse schedule, one could then test whether the same set of original pairs shows a gain at equal added elongation and a loss at equal shape.

\Needspace{15\baselineskip}
\phantomsection
\section*{Acknowledgements}

\addcontentsline{toc}{section}{Acknowledgements and declarations}
The computations were performed on the $\pi$~2.0 and Siyuan-1 clusters supported by the Center for High Performance Computing at Shanghai Jiao Tong University.
\Needspace{5\baselineskip}
\paragraph{Author contributions.} L.W. contributed to code development, performed the simulations, analyzed the data, prepared the figures, and wrote the initial manuscript draft. T.Z. designed the study, wrote the initial simulation code, supervised the project, contributed to scientific discussions, and revised the manuscript.

\paragraph{Funding information.} T.Z. acknowledges financial support from the National Natural Science Foundation of China (Grant No.~22303051).

\paragraph{Competing interests.} The authors declare no competing interests.

\Needspace{6\baselineskip}
\paragraph{Data and code availability.}
The simulation code and underlying data are available in \href{https://github.com/LiyangWang-hash/spheroid-shape-and-contacts/releases/tag/v1.3.0}{GitHub release v1.3.0}. Supplementary Material~S1 includes the analysis and plotting scripts for this article, additional measurements and a guide to the data.

\paragraph{Disclosure of generative AI use.}
OpenAI Codex assisted with code implementation and manuscript drafting.

\clearpage
\captionsetup{font=small,width=.98\textwidth}
\appendix
\numberwithin{equation}{section}
\numberwithin{figure}{section}
\numberwithin{table}{section}
\renewcommand{\theHfigure}{app.\Alph{section}.\arabic{figure}}
\renewcommand{\theHtable}{app.\Alph{section}.\arabic{table}}
\renewcommand{\theHequation}{app.\Alph{section}.\arabic{equation}}
\appendixsection{Vertex dynamics and exchange rules}{app:methods}

\subsection{Cellular mechanics and activity}
We use an extension of the three-dimensional vertex model of Zhang and Schwarz \cite{zhang2022,zhangschwarzTVM}. Each polyhedral cell has volume $V_i$ and surface area $A_i$. A surface tension $\Gamma$ acts on exposed faces $f$ of the aggregate. The energy is
\begin{equation}
 E_{\mathrm{VM}}=K_V\sum_i (V_i-V_0)^2+
 K_A\sum_i(A_i-A_0)^2+\Gamma\sum_{f\in\partial\Omega} A_f .
 \label{eq:energy}
\end{equation}
At fixed geometry, $A_0$ sets the deviation of each cell surface from its preferred area and hence the force on shared vertices. During activation each cell also propels its vertices along its unit polarity $\vct p_i$. Summing the contributions at vertex $a$ gives
\begin{equation}
\dot{\vct r}_a=-\mu\nabla_a E_{\mathrm{VM}}
 +v_0(t)\sum_{i\in\mathcal O_a}\vct p_i+\vct\zeta_a(t).
\label{eq:position}
\end{equation}
Here $\mathcal O_a$ is the set of tissue cells sharing vertex $a$, and $\mu$ is the vertex mobility. The coefficient $v_0$ sets the strength of propulsion along each polarity. The speed of a cell also depends on mechanical resistance and the motion of its neighbors. The Cartesian components of the independent translational noise obey
\begin{equation}
\langle\zeta_{a\ell}(t)\zeta_{bm}(t')\rangle
=2\mu k_B\Theta\,\delta_{ab}\delta_{\ell m}\delta(t-t').
\end{equation}
Their displacement contribution over a step $\Delta t$ is $\sqrt{2\mu k_B\Theta\Delta t}\,\vct\xi_a$, where the components of $\vct\xi_a$ are independent standard normal variates. The parameter $\Theta$ sets the model fluctuation amplitude.

Polarity changes through alignment with neighboring cells, short-range separation, and rotational fluctuations. Let $\mathcal N_i$ contain the tissue cells sharing a face with cell $i$, and let $\widehat{\overline{\vct p}}_{\mathcal N_i}$ be their normalized mean polarity. With $\mathsf P_i=\mathsf I-\vct p_i\vct p_i^{\mathsf T}$, the polarity update is
\begin{equation}
\begin{aligned}
\vct u_i={}&\vct p_i+\Delta t\,\mathsf P_i\bigl[
\alpha(\widehat{\overline{\vct p}}_{\mathcal N_i}-\vct p_i)+\vct s_i\bigr]\\
&+\sqrt{2D_r\Delta t}\,\mathsf P_i\vct\xi_i^{\rm rot},\\
\vct p_i(t+\Delta t)={}&\vct u_i/|\vct u_i|.
\end{aligned}\label{eq:polarity}
\end{equation}
Projection keeps the steering and noise perpendicular to the current polarity. The final normalization restores unit length. The components of $\vct\xi_i^{\rm rot}$ are independent standard normal variates drawn independently of translational noise. Alignment uses the previous polarities of all cells and vanishes if the mean neighbor polarity is zero.

When neighboring cell centers come unusually close, the separation term turns their polarities apart according to
\begin{equation}
\vct s_i=\frac{\beta}{n_i^{\mathrm{close}}}
\sum_{j\in\mathcal N_i^{\mathrm{close}}}
\left(1-\frac{d_{ij}}{R_s}\right)
\frac{\vct x_i-\vct x_j}{d_{ij}}.
\end{equation}
Here $\vct x_i$ is the mean position of the vertices of cell $i$, $d_{ij}=|\vct x_i-\vct x_j|$ and $n_i^{\rm close}$ counts the neighbors in the sum. The sum includes its face-sharing neighbors with center separation $10^{-3}<d_{ij}<R_s$ and vanishes if this set is empty. Polarities start isotropically, evolve throughout preparation and recovery, and update before vertex motion at each step. Cells may exchange neighbors as they deform. No term in Eq.~\ref{eq:position} selects a common axis across packings.

\subsection{Parameters and integration}\label{app:times}
We measure length in units of $V_0^{1/3}$ and time in model units. With $V_0=\mu=k_B=1$, the mechanical parameters are $K_V=10$, $K_A=1$, $\Theta=10^{-4}$ and $\Gamma=0.5$ except where we vary $\Gamma$ in Sec.~\ref{sec:chi}. During rest we set $v_0=0$. Alignment ($\alpha=0.001$), separation ($\beta=0.5$, $R_s=0.5$) and rotational diffusion ($D_r=2\times10^{-4}$) remain active. We integrate at step 0.005 and attempt exchanges every 0.1 when an edge falls below 0.02. A local change of mesh need not alter the set of neighboring cell pairs.

\paragraph{Rounding and persistence.}
A freely diffusing unit vector in three dimensions has an orientational correlation $\exp(-2D_rw)$ and a persistence time $\tau_p=(2D_r)^{-1}=2500$. With both steering terms active, the measured correlation $C_p=\langle\vct p_i^{\rm off}\cdot\vct p_i^{\rm restart}\rangle$ lies slightly above this reference (Table~\ref{tab:times}).

Alignment alone can turn a polarity by at most $\alpha w=0.30$ radians in 300 units, since projecting a unit vector cannot increase its length. The larger coefficient $\beta$ acts only on close neighbors. In all 27 fluid-like histories, every neighboring pair lay outside this range at switch-off and restart, though pairs could enter it in between.

\begin{table}[!htbp]
\centering
\caption{\textbf{Shape relaxation and polarity at restart.} For a 50-unit first pulse, $N=250$ and $\Gamma=0.50$, we average $S(w)=(A_w-1)/(A_1-1)$ within packing and then over nine packings. The early reference time $\tau_{\rm relax}=-50/\ln\bar S_1$ uses all 27 histories per material. The last two rows compare the same nine histories (seed 123). $S_{\exp}=\exp(-w/\tau_{\rm relax})$ extrapolates the early decay to restart.}
\label{tab:times}
\small
\setlength{\tabcolsep}{5pt}
\begin{tabular}{@{}lrrrrrrr@{}}
\toprule
Tissue & $n$ & $w$ & $\tau_{\rm relax}$ & $w/\tau_p$ & $\overline{S(w)}$ & $S_{\exp}$ & $C_p$\\
\midrule
Solid-like & 27 & 300 & 89 & 0.12 & 0.381 & 0.035 & 0.896\\
Fluid-like & 27 & 300 & 122 & 0.12 & 0.137 & 0.085 & 0.896\\
\midrule
Fluid-like & 9 & 300 & 122 & 0.12 & 0.137 & 0.085 & 0.900\\
Fluid-like & 9 & 500 & 122 & 0.20 & 0.071 & 0.016 & 0.843\\
\bottomrule
\end{tabular}
\end{table}

The solid-like spheroids round faster at first ($\bar S_1=0.571$ versus 0.663), yet retain more elongation at $w=300$. Extrapolating a single exponential from the first 50 units underestimates the residual elongation in both materials, even when we extrapolate each history separately before averaging. Equation~\ref{eq:delivery} applies the first measured fraction to a second interval of the same duration, avoiding this long-time extrapolation.

\appendixsection{Measurements and paired comparisons}{app:inference}

\subsection{Sampling and uncertainty}

For each material we used nine 250-cell packings with three dynamical seeds each (123, 456 and 789). At age $1500+T_1+w$, where $T_1$ is the first pulse duration, we branched all test strengths and the free control from the same geometry and random state. Figures~\ref{fig:restart}--\ref{fig:perm} use all three seeds for $T_1=50$ and $w=0,300$. Figure~\ref{fig:alignment} tests the scaling on seeds 456 and 789 separately from the original series (123).

We averaged eligible seeds within each packing. To obtain pointwise 95\% percentile intervals we resampled the nine packings 50\,000 times with replacement, keeping all observations from a packing together. In Fig.~\ref{fig:restart} the paired change in $K$ at $\epsilon=0.05$ was $-1.79$~pp ($-2.12$ to $-1.46$).

\subsection{Matching endpoints and resolving gaps in contact}\label{app:tracking}

Principal axis lengths are the square roots of the eigenvalues of the volume covariance matrix. We interpolated crossings between samples at most 0.5 units apart, using contacts through the last completed step. All short histories reached $A_\ast=A_1+0.020$ at $r=1.5$.

\begin{figure}[!htbp]
\centering
\includegraphics[width=\linewidth]{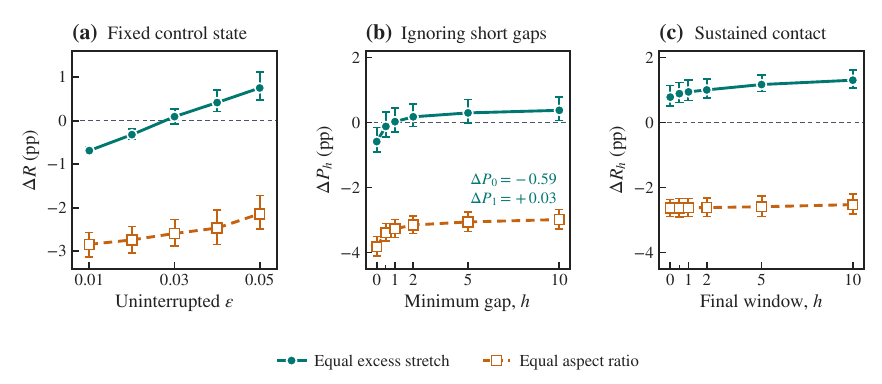}
\caption{\textbf{Matching the control and resolving breaks in contact.}
Differences are paused minus uninterrupted (fluid-like, $r=1.5$). (a)~Each control state sets both the excess stretch and aspect ratio to match separately in the rested trajectory (27, 27, 27, 26 and 24 pairs).
(b,c)~At $\epsilon=0.05$ or $A_\ast$, $P_h$ ignores gaps shorter than $h$ and $R_h$ requires contact throughout the final $h$ units (27 pairs). Bars give pointwise 95\% intervals over nine packings.}
\label{fig:windows}
\end{figure}

To hold the uninterrupted endpoint fixed, we recorded its aspect ratio and excess stretch at the same instant. We then followed the paused copy to each of these values in turn (Fig.~\ref{fig:windows}a). With the control at $\epsilon=0.05$, the 24 eligible histories gave $\Delta R=+0.75$~pp at matched stretch and $-2.14$~pp at matched shape. All nine packing means changed sign. Fixing the control at $A_\ast$ gave $-0.06$~pp at matched stretch ($-0.19$ to $+0.08$, 27 pairs).

At $r=1$ both branches reached $A_\ast$ within 50 units in 19 of 27 fluid-like and 8 of 27 solid-like histories. In every such pair the uninterrupted control retained more contacts at $A_\ast$. In the 19 fluid-like pairs the contrast again reversed, from $+0.67$~pp at $\epsilon=0.05$ to $-2.52$~pp at $A_\ast$. No pair reached $A_\ast$ at weaker drive.

One model unit spans 200 integration steps and ten checks for exchange. We combined all updates within each step and classified each reunited pair by its longest absence. Pairs with all gaps shorter than one unit contribute to $P_1-P$ and those with any gap of at least one unit to $R-P_1$.

For $R_h$ we require uninterrupted contact over the final $h$ units, extending into the pause or first pulse if necessary. At $h=10$ and $\epsilon=0.05$, 1.02\% of original pairs after rest and 0.16\% without rest had both an earlier gap of at least one unit and continuous contact throughout this window (Table~\ref{tab:gap}). Requiring this final stretch of contact removed more late reunions from the uninterrupted controls, increasing the difference between groups.

\begin{table}[!htbp]
\centering
\caption{\textbf{Contact history in fluid-like tissue.} Paused minus uninterrupted (pp, 95\% intervals) at $r=1.5$, $\epsilon=0.05$ and $A_\ast$ ($n=27$). Sampling every unit from the first pulse includes the exact endpoint. The final row fixes the control at $\epsilon=0.05$ as in Fig.~\ref{fig:windows}a ($n=24$).}
\label{tab:gap}
\small
\setlength{\tabcolsep}{5pt}
\begin{tabular}{@{}lcc@{}}
\toprule
Contact rule & Equal added stretch & Equal aspect ratio \\
\midrule
Present at measurement, $R$ & $+0.78\;[+0.50,+1.14]$ & $-2.63\;[-2.89,-2.36]$ \\
Present throughout, $P$ & $-0.59\;[-0.90,-0.15]$ & $-3.83\;[-4.11,-3.50]$ \\
Ignore gaps shorter than 1, $P_1$ & $+0.03\;[-0.29,+0.45]$ & $-3.27\;[-3.53,-2.98]$ \\
Sample every unit & $-0.18\;[-0.48,+0.24]$ & $-3.50\;[-3.77,-3.19]$ \\
Present for final 10 units, $R_{10}$ & $+1.30\;[+1.06,+1.62]$ & $-2.53\;[-2.81,-2.21]$ \\
\midrule
Rejoined, all gaps $<1$ & $+0.61\;[+0.54,+0.69]$ & $+0.56\;[+0.46,+0.64]$ \\
Rejoined, any gap $\geq 1$ & $+0.76\;[+0.67,+0.83]$ & $+0.64\;[+0.58,+0.69]$ \\
Any gap $\geq 1$ and present for final 10 & $+0.86\;[+0.77,+0.95]$ & $+0.59\;[+0.53,+0.65]$ \\
\midrule
Same reference, final 10 units & $+1.30\;[+1.06,+1.61]$ & $-2.04\;[-2.46,-1.54]$ \\
\bottomrule
\end{tabular}
\end{table}

\FloatBarrier
\subsection{Local displacements and short edges}\label{app:direction}

Let $P_i$ remove the fit to $X_i$ in Eq.~\ref{eq:d}. With $U_i=P_iY_i(300)/\sqrt{n_i}$ and $D_i(w,t)=P_iB_i(w,t)/\sqrt{n_i}$ evaluated as in Eq.~\ref{eq:conversion} at time $t$, the projection is
\begin{equation}
 C_w(t)=-\frac{\sum_i U_i:D_i(w,t)}{\sum_i\|U_i\|_{\rm F}^2}.
 \label{eq:oppose}
\end{equation}
Here the colon denotes the Frobenius inner product. We use the same 300-unit recoil $U_i$ for $t=25$ and 50. At $w=0$ the first $t$ units of the free trajectory enter both $U_i$ and $D_i$.

During rest the fraction of edges shared by three tissue cells with $0.02\leq\ell<0.04$ fell in every fluid-like history, from 3.47\% to 0.97\% on average (paired change $-2.50$~pp, $-2.67$ to $-2.34$). The decrease persisted with upper cutoffs of 0.03 and 0.05.

\Needspace{7\baselineskip}
\subsection{Early scaling and full-pulse prediction}\label{app:curves}

For Fig.~\ref{fig:alignment} we interpolated $Q_r$ at $t=X/r$ for $X=5,10,15,20,25$ for $r=0.5,0.75,1.5$. Matching $X$ in place of $t$ reduced the RMSE from 0.089 to 0.015 in solid-like tissue and from 0.110 to 0.011 in fluid-like tissue. The original solid-like series gave a less certain reduction (0.102, $-0.014$ to $0.139$).

Over the full pulse ($t=5,10,\ldots,50$), scoring errors in pp gives more weight to the large response at $r=1.5$. In the solid-like repeats, calibrating $\eta_{\rm s}$ reduced the displacement model's RMSE from 0.512 to 0.199~pp. The calibrated fixed delay gave 0.136~pp (difference $-0.063$~pp, $-0.140$ to $+0.026$).

To test the constant-rate assumption we shifted the measured mean uninterrupted curve at each strength by the local delay, interpolating at $[t-\tau_i]_+$ and averaging over cells and histories. With these curves the RMSE was 0.032~pp for the displacement delay and 0.265~pp for the fixed delay (fixed minus displacement $+0.232$~pp, $+0.109$ to $+0.263$). We resampled curves and delays together by packing.

\subsection{Longer pauses and larger spheroids}\label{app:longmethods}

Supplementary Fig.~S1 compares 300- and 500-unit pauses in nine fluid-like packings ($r=1.5$, seed 123). Both $Q$ curves share a denominator in each resample. The long pulses in Table~\ref{tab:return} use three packings at every size (indices 0--2, seed 123), including two original 250-cell packings.

\subsection{Rotation, local permutation and selection at equal stretch}\label{app:perm}

At each wait the four assignments share the geometry, random state and free control. We drew one axis $\hat{\vct n}$ uniformly per packing and seed, independently of spheroid shape, for both waits, strengths and angles. Polarity dynamics resumed immediately.

A rigid rotation gives $\vct p\cdot\vct p'=\cos\theta+(1-\cos\theta)(\hat{\vct n}\cdot\vct p)^2$. At $120^\circ$ the mean over axes is zero, but a polarity along the axis is unchanged and a perpendicular one has overlap $-1/2$. The mean over cells ranged from $-0.15$ to $+0.10$ across the 27 histories at either wait. With one axis per history, the intervals in Table~\ref{tab:turn} combine variation in loading direction and in local geometry.

We bisected centroids at the median along the widest coordinate to form 32 groups of seven or eight cells. Within each we sampled uniformly from permutations with no fixed points, using the same assignment at both strengths. Mean neighbor alignment fell from 0.42 to 0.25 without rest and from 0.46 to 0.28 after rest.

\begin{table}[!htbp]
\centering
\caption{\textbf{Paired changes in excess turnover.} Each entry gives the change from the original assignment in pp and its pointwise 95\% interval. The last column measures how much the pause changes the response to the intervention. All rows include nine packings. At the stretch threshold, $n$ counts histories with all four crossings.}
\label{tab:turn}
\small
\setlength{\tabcolsep}{3.3pt}
\begin{tabular}{@{}rlrccc@{}}
\toprule
$r$ & Intervention & $n$ & $\delta K_0$ & $\delta K_{300}$ & $\delta K_{300}-\delta K_0$\\
\midrule
\multicolumn{6}{@{}l}{\emph{First crossing of $\epsilon=0.05$}}\\[2pt]
1 & $60^\circ$ & 24 & $0.001\;[-0.43,0.50]$ & $0.01\;[-0.11,0.17]$ & $0.01\;[-0.35,0.35]$\\
 & $120^\circ$ & 19 & $-0.19\;[-0.87,0.57]$ & $0.11\;[0.02,0.23]$ & $0.30\;[-0.37,0.94]$\\
 & Permutation & 25 & $-0.83\;[-1.04,-0.62]$ & $0.05\;[-0.03,0.13]$ & $0.88\;[0.64,1.12]$\\
\addlinespace[2pt]
1.5 & $60^\circ$ & 27 & $-0.03\;[-0.70,0.70]$ & $-0.04\;[-0.58,0.38]$ & $-0.01\;[-0.40,0.36]$\\
 & $120^\circ$ & 26 & $0.05\;[-1.47,1.41]$ & $-0.35\;[-0.98,0.18]$ & $-0.40\;[-1.27,0.59]$\\
 & Permutation & 26 & $-1.00\;[-1.41,-0.67]$ & $0.11\;[0.02,0.23]$ & $1.11\;[0.70,1.63]$\\
\midrule
\multicolumn{6}{@{}l}{\emph{At $t=10$}}\\[2pt]
1 & $60^\circ$ & 27 & $-0.28\;[-0.41,-0.17]$ & $-0.04\;[-0.07,-0.003]$ & $0.25\;[0.14,0.37]$\\
 & $120^\circ$ & 27 & $-0.90\;[-1.08,-0.70]$ & $-0.002\;[-0.04,0.03]$ & $0.89\;[0.69,1.09]$\\
 & Permutation & 27 & $-0.65\;[-0.84,-0.42]$ & $0.002\;[-0.05,0.07]$ & $0.65\;[0.41,0.85]$\\
\addlinespace[2pt]
1.5 & $60^\circ$ & 27 & $-0.49\;[-0.59,-0.39]$ & $0.05\;[-0.01,0.11]$ & $0.54\;[0.46,0.63]$\\
 & $120^\circ$ & 27 & $-1.44\;[-1.56,-1.32]$ & $-0.02\;[-0.06,0.02]$ & $1.43\;[1.28,1.55]$\\
 & Permutation & 27 & $-1.02\;[-1.19,-0.81]$ & $-0.01\;[-0.08,0.04]$ & $1.00\;[0.79,1.19]$\\
\bottomrule
\end{tabular}
\end{table}

\paragraph{Selection at equal stretch.}
Matching stretch selects spheroids that elongate readily along the new directions. After a $120^\circ$ rotation at $r=1$, 21 of 27 uninterrupted spheroids reached $\epsilon=0.05$ within 50 units. Requiring all four crossings left 19. The rotated controls gained 0.058 in $A$ in these 19 histories and lost 0.008 in the other eight. Yet this selection barely affected turnover at $t=10$. It changed $\delta K_0$ from $-0.90$ to $-0.91$~pp and left $|\delta K_{300}|<0.01$~pp. At $r=1.5$ either change was at most 0.02~pp.

\begin{figure}[!htbp]
\centering
\includegraphics[width=\linewidth]{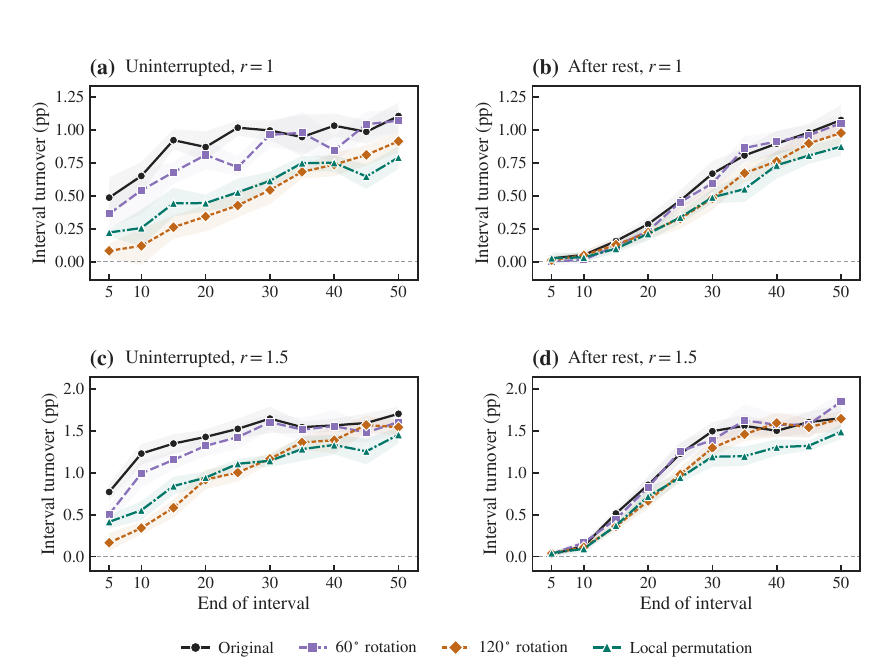}
\caption{\textbf{Turnover relative to the start of each five-unit interval.}
Each copy supplies a new reference graph every five units. Points show driven minus free turnover, with pointwise 95\% bands over nine packings (three seeds each). After rest the curves are closest in the first intervals and separate later, particularly for local permutation.}
\label{fig:interval}
\end{figure}

\paragraph{Time to threshold.}
In the 19 matched histories rotation nearly doubled the time to threshold without rest (15.3 to 29.7), compared with a smaller increase after rest (15.4 to 18.7). Measuring both rested branches at the earlier crossing gave $\delta K_{300}=+0.04$~pp ($-0.07$ to $+0.15$), and at the later crossing $-0.09$~pp ($-0.25$ to $+0.05$). Over the full pulse at $r=1$, rotation reduced the mean rise in $A$ from 0.096 to 0.041 without rest and from 0.145 to 0.137 after rest (all 27 histories). At $r=1.5$ rotation reduced $C_{300}(50)$ from 0.98 to 0.002. Figure~\ref{fig:interval} follows exchange over five-unit intervals at both strengths.

\paragraph{Normalization after rotation.}
For the full pulse, $K_0(50)$ increased more steeply with strength after rotation. Dividing by this endpoint changed the ordering of the time and drive errors. Neither comparison clearly favored one scaling across packings.

\appendixsection{Interface area and the time to recover shape}{app:cost}

At the first return to $A_1$, we compared the driven spheroid with its freely relaxing copy. All terms in Eq.~\ref{eq:cost} use the pre-pulse contact count as denominator. We classified faces at restart as small if their area fell below the tenth percentile of internal face areas at first switch-off in the short fluid-like protocol (cutoff $0.00653\,V_0^{2/3}$). These faces accounted for 1.10 of the 1.76~pp lost on restarting propulsion in fluid-like tissue.

Small faces were also more likely to disappear before the spheroid reached $A_\ast$. Among original contacts present at restart, we compared each lost pair with every retained pair in the same spheroid. The lost pair had the smaller face at restart in 96\% of comparisons in the short fluid-like runs. The fraction of small faces varied little with spheroid size, but the time available for exchange differed. In the long protocol, the 500- and 1000-cell spheroids continued losing contacts after $t=25$ until they regained $A_1$ (Supplementary Table~S1).

\appendixsection{Direct stops and subsequent rounding}{app:release}

\subsection{Stopping rule and paired measurements}

We switched off propulsion at the end of the first step with $A\geq A_\ast$, after any exchanges. All four protocols in Table~\ref{tab:release} reached the target within 100 units. Over the next 100 units we sampled shape every 0.5 units and used every contact change to reconstruct $R$ and $P$.

\begin{table}[!ht]
\centering
\caption{Direct stops in 250-cell spheroids. Of 27 histories per row, $n_{50}$ reached $A_\ast$ within 50 units. Means include all arrivals. The last three columns give values 50 units after release. Retentions are percentages of original contacts.}
\label{tab:release}
\small
\begin{tabular}{@{}lrrrrrrrr@{}}
\toprule
Material & $w$ & $r$ & $n_{50}$ & Time to target & $R_{\rm off}$ & $A$ & $R$ & $P$\\
\midrule
Fluid-like & 0 & 1 & 27 & 11.09 & 95.30 & 1.10294 & 94.65 & 92.70\\
 & 300 & 1 & 19 & 49.87 & 92.49 & 1.10327 & 91.87 & 88.91\\
 & 300 & 1.25 & 24 & 37.40 & 92.75 & 1.10256 & 92.18 & 89.29\\
 & 300 & 1.5 & 27 & 30.38 & 92.96 & 1.10283 & 92.24 & 89.36\\
\addlinespace
Solid-like & 0 & 1 & 25 & 20.45 & 98.93 & 1.08022 & 98.40 & 98.36\\
 & 300 & 1 & 9 & 58.25 & 98.06 & 1.08028 & 97.65 & 97.56\\
 & 300 & 1.25 & 23 & 40.33 & 98.17 & 1.07975 & 97.74 & 97.68\\
 & 300 & 1.5 & 27 & 31.32 & 98.23 & 1.07894 & 97.79 & 97.72\\
\bottomrule
\end{tabular}
\end{table}

Only three of the 216 direct stops left the spheroid within 0.020 of the target at $u=50$. Raising $r$ from 1 to 1.5 after rest preserved an extra 0.37~pp of original contacts in fluid-like tissue (0.22--0.53) and 0.13~pp in solid-like tissue (0.06--0.20). The latter gain depends on including slow arrivals. A 50-unit limit would leave nine pairs from five packings and a mean gain of 0.00~pp ($-0.09$ to $+0.09$).

For $r=1.25$ we estimated the loss scale and delays from the other eight packings. Including the delay in Eq.~\ref{eq:release} reduced the RMSE relative to linear loss in $rt$ from 0.60 to 0.46~pp in fluid-like tissue and from 0.17 to 0.15~pp in solid-like tissue.

\begin{figure}[H]
\centering
\begin{minipage}[c]{.47\linewidth}
\includegraphics[width=\linewidth]{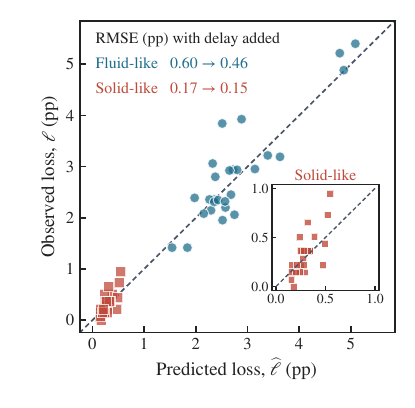}
\end{minipage}\hfill
\begin{minipage}[c]{.49\linewidth}
\captionsetup{width=\linewidth,justification=raggedright,singlelinecheck=false}
\caption{\textbf{Contact loss given the measured arrival time.} At $r=1.25$ and $w=300$, Eq.~\ref{eq:release} predicts loss from restart to $A_\ast$ using the observed duration. Each material contributes 27 histories. Arrows compare RMSE for linear loss in $rt$ and for the delay model. The inset enlarges the solid-like data. Dashed lines denote equality.}
\label{fig:intermediate}
\end{minipage}
\end{figure}

At a common time, 50 units after the unit pulse reached $A_\ast$, spheroids driven harder had relaxed longer and were rounder. Their retention gain was 0.31~pp in fluid-like tissue (0.16--0.49) and 0.02~pp in solid-like tissue ($-0.04$ to $+0.07$).

\Needspace{9\baselineskip}
\subsection{Recovery over successive cycles}\label{app:optical}

A change in the recovery fraction between pulses would shift the shape at observation. In four cyclic compression traces from Pandey \emph{et al.} \cite{pandey2026}, the fraction of the midplane area change remaining a quarter period after unloading increased over three cycles. We digitized Figs.~2B and 4A1,B1 of \href{https://arxiv.org/pdf/2509.17294v1}{the preprint}, corresponding to Figs.~2B and 4A,C of the published paper. For the stopping rule in Eq.~\ref{eq:delivery}, the corresponding measurement is the fraction of elongation retained over the intended release-to-observation interval.

\appendixsection{Shape compensation and the effect of surface tension}{app:delivery}

\subsection{Accuracy at the observation time}\label{app:accuracy}

We chose the fractional recovery rule in Eq.~\ref{eq:delivery} using the direct stops and 72 fixed-duration trajectories. In fluid-like tissue the fraction remaining after the first release predicted the shape after the second more accurately than subtracting the absolute recoil $A_1-A_{1,50}$. We tested the higher stopping threshold on the same packings and seeds, allowing 200 units to reach it. With $S_2=(A_{50}-1)/(A_{\rm off}-1)$ the error separates into a change in recovery fraction and a contribution from stepping past the threshold,
\begin{equation}
 A_{50}-A_\ast=(A_\ast-1)\left(\frac{S_2}{S_1}-1\right)
             +S_2(A_{\rm off}-A_{\rm cmd}).
 \label{eq:deliveryerror}
\end{equation}

With a tolerance of 0.020, all 54 trajectories met the target at every sample from 41 to 57 units after release. Continued rounding left only two within range by 100 units. At the intended observation time ($u=50$), all 27 spheroids at each strength were within 0.010. Tightening the tolerance to 0.005 left 22 at unit strength and 17 at $r=1.5$, with a general tendency toward undershoot.

\subsection{Duration and contact cost of the second pulse}

We inferred $g=k[a_w+(A_\ast-A_w)/(1-\exp(-kt_1))]$ in Eq.~\ref{eq:kinematic} from the time $t_1$ to $A_\ast$ at unit drive. For each packing we estimated the loss scale and delay distribution from the other eight packings.

\begin{table}[!ht]
\centering
\caption{\textbf{Mean duration and contact loss at the compensated threshold.} Each strength uses 27 fluid-like histories. Both predictions use the unit-drive time to $A_\ast$ and the same unit-drive estimate of loss during free rounding. Here $\ell$ is the loss at switch-off, $R_{50}$ the retention 50 units later and RMSE the root-mean-square error across histories.}
\label{tab:delivery}
\small
\begin{tabular}{@{}llrrrrrr@{}}
\toprule
$r$ & & Time & RMSE & $\ell$ (pp) & RMSE & $R_{50}$ (\%) & RMSE (pp)\\
\midrule
1 & Predicted & 94.62 & 6.03 & 7.76 & 1.28 & 87.23 & 1.15\\
  & Observed & 94.29 & & 7.39 & & 87.65 & \\
\addlinespace
1.5 & Predicted & 52.28 & 2.05 & 6.08 & 0.71 & 88.91 & 0.80\\
    & Observed & 52.37 & & 6.17 & & 88.78 & \\
\bottomrule
\end{tabular}
\end{table}

Comparing spheroids at a common shape gave essentially the same advantage for the stronger pulse as comparing them at a common time after release. The gain was 1.13~pp at the return through $A_\ast$ (0.72--1.57) and at $u=50$ (0.73--1.56). Even with observed durations, Eq.~\ref{eq:release} gave mean losses of 7.72 and 6.09~pp, overestimating the gain by about half a percentage point.

\Needspace{9\baselineskip}
\subsection{Changing surface tension at fixed switch-off shape}\label{app:gamma}

We used nine fluid-like packings with seed 123 after a 50-unit first pulse and a 300-unit pause. Both strengths started from the same geometry, polarities and random state with $g$, $a_w$ and $a_c$ fixed at their reference values. For the loss law we used the reference distribution of displacements and the mean loss across all 27 histories. In the one incomplete high-tension pair the stronger pulse reached the threshold with $X=135.09$, while the unit pulse was still 0.0011 below it at $X=200$. The unit pulse had already used more drive, but its retention at the threshold is unknown.

\begin{table}[!htbp]
\centering
\caption{Changing $\Gamma$ at restart. Means over pairs reaching the same switch-off threshold. The middle row is the original seed-123 reference. Predictions use $k\propto\Gamma$, measured $\lambda$ and Eq.~\ref{eq:release}. $\Delta R$ is the stronger pulse's gain 50 units after switch-off, in pp.}
\label{tab:gamma}
\small
\begin{tabular}{@{}cccccccc@{}}
\toprule
$\Gamma$ & Pairs & $\chi$ & $\widehat F$ & $F$ & $\widehat{\Delta R}$ & $\Delta R$ & 95\% interval for $\Delta R$\\
\midrule
0.25 & 9/9 & 0.285 & 0.062 & 0.077 & 0.51 & 0.52 & 0.23--0.78\\
0.50 & 9/9 & 0.570 & 0.165 & 0.168 & 1.86 & 1.20 & 0.79--1.64\\
0.60 & 8/9 & 0.654 & 0.207 & 0.208 & 2.40 & 1.56 & 1.10--2.05\\
\bottomrule
\end{tabular}
\end{table}

Among the eight packings that completed both pulses at both test tensions, increasing $\Gamma$ raised $F$ by 13.6 percentage points (95\% interval 11.3--16.2). Across the 17 completed pairs, scaling $k$ with tension gave RMSEs of 0.028 in $F$ and 0.89~pp in $\Delta R$. Estimating $k$ from the first 50 units of free rounding at each new tension gave 0.037 and 1.22~pp, respectively.

\paragraph{Sensitivity to the rounding rate.}
Near the threshold the net rate under unit drive is $g(1-\chi)$. When this rate is small, a modest change in $k$ can appreciably lengthen the predicted unit pulse while barely affecting the stronger one. In one high-tension packing the independently measured $k$ was 12\% higher than the scaled value. This raised $\chi$ from 0.75 to 0.84, stretching the predicted duration from 128 to 152 units at $r=1$ but only from 63 to 66 at $r=1.5$. That extra time also inflated the predicted contact gain. Omitting this packing at both tensions reversed the error ranking for both observables, so neither estimate of $k$ had a consistent advantage.

\begin{figure}[H]
\centering
\begin{minipage}[c]{.47\linewidth}
\includegraphics[width=\linewidth]{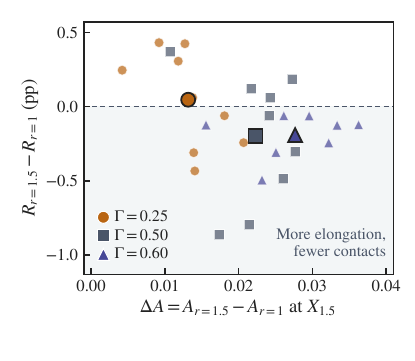}
\end{minipage}\hfill
\begin{minipage}[c]{.49\linewidth}
\captionsetup{width=\linewidth,justification=raggedright,singlelinecheck=false}
\caption{\textbf{Equal drive in Fig.~\ref{fig:gamma}c.} At $X_{1.5}$ the two pulses have run for different times $X_{1.5}/r$. Differences are stronger minus unit drive, before relaxation. Large outlined symbols show means at each tension. The stronger pulse elongated all 26 spheroids more. At the highest tension all eight also retained fewer original contacts (shaded region).}
\label{fig:equaldrive}
\end{minipage}
\end{figure}

\paragraph{Contact gain.}
For Eq.~\ref{eq:gain} we used the unit-drive graph at the last step at or before $X_{1.5}$ (Fig.~\ref{fig:equaldrive}). At high tension the loss over the extra interval fell short of $b_R(X_1-X_{1.5})$ by 0.61~pp (0.17--1.01). Free rounding changed the gain by $-0.06$~pp ($-0.29$ to $+0.16$). Supplementary Figs.~S2 and S3 follow changes in interface area and contact history.

\FloatBarrier
\clearpage

\pdfbookmark[0]{Supplementary Material S1}{s1}
\begin{center}
{\Large\bfseries Supplementary Material S1\par}
\end{center}
\counterwithout{figure}{section}
\counterwithout{table}{section}
\counterwithout{equation}{section}
\setcounter{section}{0}
\setcounter{figure}{0}
\setcounter{table}{0}
\setcounter{equation}{0}
\renewcommand{\theHsection}{suppl.\arabic{section}}
\renewcommand{\theHfigure}{suppl.\arabic{figure}}
\renewcommand{\theHtable}{suppl.\arabic{table}}
\renewcommand{\theHequation}{suppl.\arabic{equation}}
\renewcommand{\thesection}{S\arabic{section}}
\renewcommand{\thefigure}{S\arabic{figure}}
\renewcommand{\thetable}{S\arabic{table}}
\renewcommand{\theequation}{S\arabic{equation}}
\noindent
We follow two sets of neighbors. The pairs in contact before the first pulse tell us what survives the entire protocol. The pairs in contact when the second pulse begins tell us how quickly the network changes once propulsion resumes.
\section{Turnover after a longer pause}\label{s:delay}

A longer pause gives cells more time to move relative to their neighbors. If that motion sets the distance needed for exchange after restart, we would expect the delay to grow with the pause. We compared the same nine fluid-like spheroids after 300 and 500 units of rest, holding both pulses fixed. The mean nonaffine displacement $d_i$ grew from 0.124 to 0.142 in units of $V_0^{1/3}$.

\begin{figure}[H]
\centering
\includegraphics[width=\linewidth]{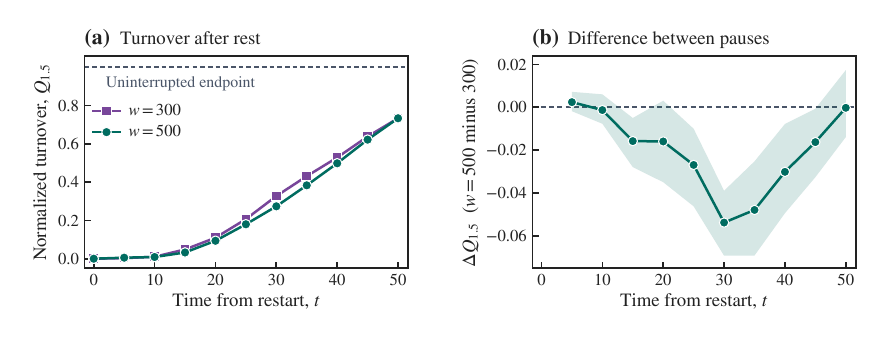}
\caption{\textbf{Turnover after the longer pause approaches that after the shorter pause.}
(a)~Both curves use the same uninterrupted endpoint (dashed line at $Q=1$) as denominator, as in Eq.~(5) of the article. The first pulse lasted 50 units and both second pulses used $r=1.5$. (b)~Longer minus shorter pause, with a pointwise 95\% interval from paired resampling of nine packings ($N=250$, seed 123).}
\label{fig:pause}
\end{figure}

The effect was easiest to see midway through the second pulse (Fig.~\ref{fig:pause}). Turnover was low in both groups for the first ten units. By $t=30$ the longer pause had left normalized turnover 0.054 lower, but exchange then accelerated enough for both groups to finish near 73\% of the uninterrupted response.

\paragraph{Relative motion within a neighborhood.}
The conversion from propulsion to relative motion in Eq.~(7) of the article uses all cells in the uninterrupted branches at unit strength (seed 123). An exchange of neighbors can itself produce nonaffine motion. We therefore repeated the comparison using only cells with unchanged neighborhoods in the driven and free branches of both materials. The absolute motion decreased in each material, but the solid-like to fluid-like ratio remained close to 0.57.

\clearpage
\section{Interface area and the time available for exchange}\label{s:original}

Spheroids that take longer to regain their shape also spend longer under propulsion. To see when their contacts disappear, we compared losses at a common time after restart and at each spheroid's first return to $A_1$. We counted original pairs that were together at restart but apart at observation.

\begin{table}[H]
\centering
\caption{\textbf{Original pairs lost by a common time and by a common shape.} Both loss columns use the number of pairs before the first pulse as denominator. All groups have $r=1.5$. The first row averages three seeds in each of nine packings, the second uses the same nine packings with seed 123, and each longer first pulse uses three packings with seed 123.}
\label{tab:duration}
\small
\begin{tabular}{@{}rrrrrr@{}}
\toprule
First pulse & Pause & Cells & Mean return time & \multicolumn{2}{c}{Loss (pp)}\\
\cmidrule(l){5-6}
 & & & & At $t=25$ & At return\\
\midrule
50 & 300 & 250 & 24.89 & 1.85 & 1.83\\
50 & 500 & 250 & 27.98 & 1.53 & 1.95\\
\addlinespace
100 & 500 & 250 & 42.58 & 1.31 & 3.63\\
100 & 500 & 500 & 43.41 & 1.80 & 4.71\\
100 & 500 & 1000 & 31.26 & 1.81 & 2.99\\
\bottomrule
\end{tabular}
\end{table}

By $t=25$ the spheroids in the first row of Table~\ref{tab:duration} had, on average, regained $A_1$. The 500- and 1000-cell spheroids had lost a similar fraction of contacts by then, but still had some way to go. The additional losses accrued on the way back to $A_1$ were largest in the 500-cell group, which took longest to return.

\paragraph{Area and contact loss.}
We compared each lost pair with every retained pair in the same spheroid, restricting both to original contacts present at restart. We gave one point if the lost pair had the smaller area at restart and half a point for a tie. Averaging first within packings and then across them gives the concordance. At $A_\ast$ in the short fluid-like protocol this score was 0.956. The area of a face thus ranked its vulnerability well, even though the fraction of small faces at restart varied little across protocols.

Previously separated pairs were also at risk. Among original contacts present at restart, 30\% of pairs that had been apart at first switch-off were absent at $A_\ast$, compared with about 3\% of those present at switch-off. Fewer than one in 250 pairs belonged to the first group, so this history affected relatively few contacts.

\paragraph{Contact thresholds in segmented images.}\label{app:organoid}
An image can register the loss of a small face even when the cells remain adjacent. To see how this affects the relation between area and loss, we analyzed six movies of growing mouse mammary organoids without applied pulses \cite{smith2023meshes,smith2023data}. We required opposed patches covering at least 2\% of the smaller cell's surface at frames 0 and 6, then checked for absence at frame 12 (11 minutes per frame).

The mean concordance was 0.750 at this cutoff and ranged from 0.715 to 0.758 at cutoffs of 4\% and 1\%. When we reversed the movies and selected pairs again at 2\%, the score was still 0.708. A small patch near the cutoff can cross it in either direction, making area predictive even in the reversed movies.

\clearpage
\section{Small interfaces during elongation}\label{s:tension}

\begin{figure}[H]
\centering
\includegraphics[width=\linewidth]{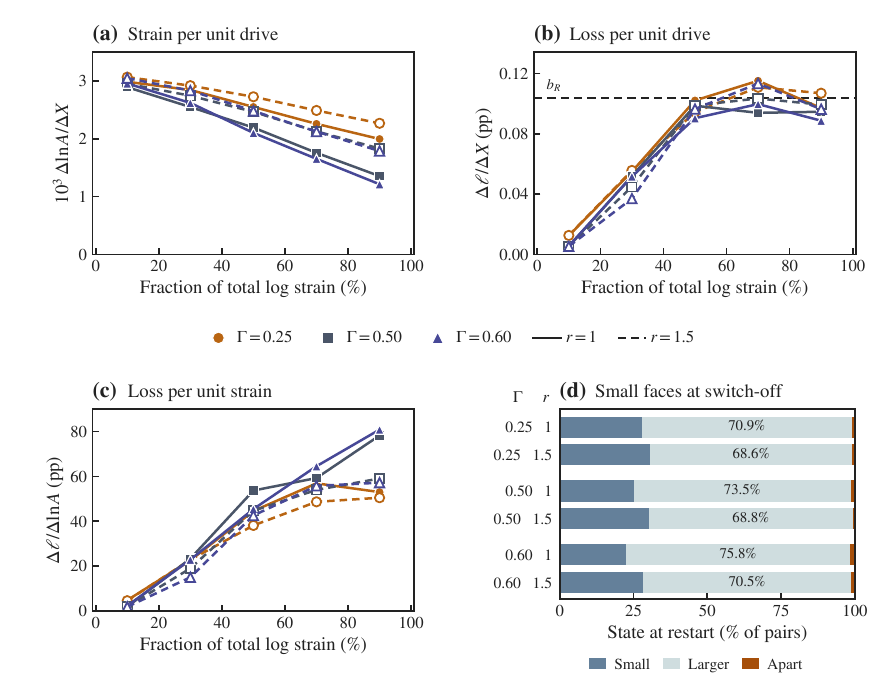}
\caption{\textbf{Contact loss during elongation and the origins of small interfaces.}
(a--c)~Each spheroid's increase in $\ln A$ from restart to switch-off is divided into five equal parts. Points show mean ratios of increments between first crossings. The line in (b) marks $b_R$.
(d)~For original pairs sharing a small face at switch-off, bars show their state at restart. Labels give the share that had a larger face. All panels average over 9, 9 and 8 completed pairs at $\Gamma=0.25$, 0.50 and 0.60 (seed 123).}
\label{fig:shapeRates}
\end{figure}

At high tension the spheroid approaches its stopping shape slowly. Comparing the middle and final fifths of the increase in $\ln A$ at unit strength, elongation per unit drive fell by about 40\%, while contact loss per unit drive changed little. Each increment of strain therefore cost more contacts near the end of the pulse (Fig.~\ref{fig:shapeRates}a--c).

\paragraph{Renewal of small interfaces.}
A small face has area below $0.00653\,V_0^{2/3}$, the lowest decile boundary at first switch-off in the short fluid-like runs (Appendix~C). At high tension roughly half the original pairs with small faces at restart had separated by switch-off, compared with about one in twenty of those with larger faces.

Given how often small faces disappeared, why were there still small faces at switch-off? We traced those interfaces back to restart (Fig.~\ref{fig:shapeRates}d). At high tension, 76\% of the small original contacts at unit drive and 71\% at the stronger drive had shared larger faces at restart. Fewer than 2\% in either group had been apart. Most of the new small faces therefore came from shrinking interfaces.

\clearpage
\section{Separations and reunions at equal integrated drive}\label{s:separation}

A spheroid can elongate more for a given drive either because propulsion is stronger or because surface tension is lower. To compare the effects on neighbors, we measured retention at $X=45$, when all branches were still under propulsion. This includes all nine packings, even the one in which the unit pulse failed to reach the high-tension target. Figure~7c of the article compares the branches later, at the stronger pulse's stopping drive and at two common shapes.

\begin{figure}[H]
\centering
\includegraphics[width=\linewidth]{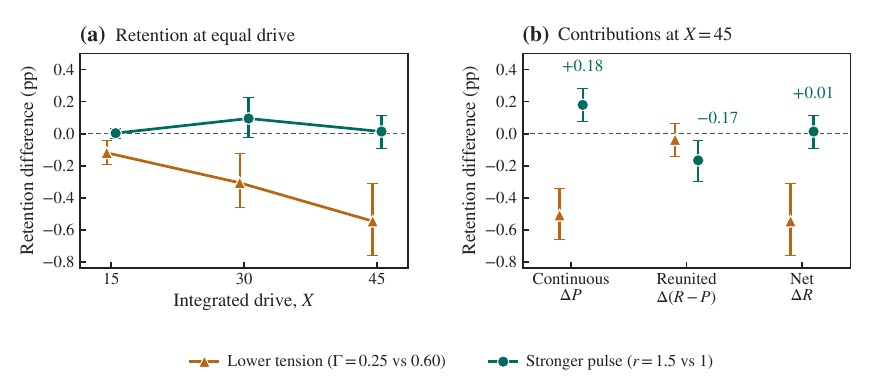}
\caption{\textbf{Retention of original contacts and its components.}
(a)~Positive differences indicate greater retention. Within each packing we averaged the effect of lowering tension over both strengths and the effect of increasing strength over both tensions.
(b)~At $X=45$, changes in continuous and reunited contacts sum to $\Delta R$. Numbers show the stronger pulse's contributions in pp. Bars give pointwise 95\% intervals over packings.}
\label{fig:balance}
\end{figure}

Although both changes increased elongation, only lowering the tension appreciably reduced retention at $X=45$. Most of the 0.54~pp loss came from pairs that no longer stayed in continuous contact (Fig.~\ref{fig:balance}).

With stronger propulsion the gain of 0.18~pp in continuous contacts was offset by 0.17~pp fewer reunited pairs, leaving a net gain of only 0.01~pp. Counting events at every integration step likewise gave about one fewer separation per hundred original pairs, offset by almost as many fewer returns. Similar retention at one instant can thus mask different histories of uninterrupted contact.

\FloatBarrier

\clearpage
\pdfbookmark[0]{References}{refs}
\begingroup
\small\raggedright
\setlength{\parskip}{0pt}
\bibliography{references}
\endgroup
\end{document}